\documentclass[12pt]{article}
\usepackage{jheppub}
\makeatletter
\def\@fpheader{}
\makeatother

\usepackage{lipsum}
\usepackage{amsmath,amssymb,graphicx,bm}
\usepackage{xcolor}

\newcommand{\dU}{\Delta U}
\newcommand{\Edot}{\dot E}
\newcommand{\psiR}{\psi^{R}}
\newcommand{\rISCO}{r_{\rm ISCO}}

\title{First-order self-force scalar-body interaction in the Kerr extreme mass ratio inspiral system}

\author[a]{Hong Guo}
\author[b]{Dicong Liang}
\author[a,c]{Lijing Shao}
\affiliation[a]{Kavli Institute for Astronomy and Astrophysics, Peking University, Beijing 100871, China}
\affiliation[b]{Department of Mathematics and Physics, School of Biomedical Engineering, Southern Medical University, Guangzhou 510515, China}
\affiliation[c]{National Astronomical Observatories, Chinese Academy of Sciences, Beijing 100101, China}

\emailAdd{hong\_guo@pku.edu.cn}
\emailAdd{dcliang@smu.edu.cn} 
\emailAdd{lshao@pku.edu.cn}


\abstract{
For a compact object inspiraling around a supermassive black hole, its interaction with the scalar field both drains orbital energy through scalar radiation and alters orbital dynamics through conservative effects. 
To study the latter at first order in the self-force expansion, we use a skeletonized particle model to compute the regular scalar field and its radial gradient for quasicircular equatorial orbits in Kerr spacetime. 
In our model we include gravitational and scalar radiation, and incorporate both the orbital frequency shift due to the radial self-force and the effective mass correction due to the regular field.
The radial scalar self-force can reverse direction as the spin of the primary black hole varies. 
However, with the binding energy prescription adopted here, the effective mass correction dominates the accumulated conservative dephasing, which retains its sign even when the radial force reverses. 
With component masses $M=10^6 M_\odot$ and $\mu=10 M_\odot$, for a one-year inspiral the conservative dephasing approximately follows $\Delta\phi_{\rm cons}\propto d^2$ where $d$ is the dimensionless scalar charge, and is much smaller than the dephasing due to adiabatic scalar radiation. 
A Fisher-matrix analysis incorporating the LISA channel responses shows that the precision of scalar charge measurements is governed primarily by the adiabatic scalar radiation. 
Nevertheless, a faithfulness analysis shows that the unfaithfulness induced by the conservative scalar self-force can exceed the distinguishability criterion at high signal-to-noise ratios, motivating to assess the conservative scalar self-force when modeling extreme mass-ratio inspiral waveforms at post-adiabatic accuracy.
}

\begin{document}
\maketitle

\section{Introduction}

Extreme-mass-ratio inspirals (EMRIs) are key targets for future space-based gravitational-wave observatories. 
These systems typically consist of a stellar-mass compact object, such as a black hole, neutron star, or white dwarf, orbiting a supermassive black hole at the center of a galaxy. 
Their mass ratios, $\epsilon=\mu/M$, typically range from $10^{-7}$ to $10^{-4}$, where $\mu$ and $M$ are the masses of the secondary compact object and the central black hole, respectively. 
In EMRI systems, gravitational radiation reaction drives a gradual inspiral of the secondary toward the central black hole.  
The inspiral can remain in the observational band of space-based gravitational-wave detectors for several years, completing approximately $10^4$-$10^5$ orbital cycles~\cite{Babak:2017tow, Barack:2018yvs, Amaro-Seoane:2012lgq}. 
Over this prolonged evolution, the gravitational-wave signal encodes detailed information about strong-field orbital dynamics, and even tiny effects on the orbital motion can accumulate enough to produce observable differences in the waveform phase. 
EMRIs thus offer prospect of precisely measuring the mass and spin of the central black hole and characterizing the spacetime geometry, as well as a unique opportunity to test the predictions of general relativity (GR) in the strong-field regime and probe possible new physics~\cite{Gair:2012nm,Barausse:2020rsu}. 
Planned space-based gravitational-wave observatories, including the Laser Interferometer Space Antenna (LISA)~\cite{LISA:2024hlh, Bayle:2022hvs}, Taiji~\cite{Hu:2017mde,Ruan:2018tsw}, and TianQin~\cite{TianQin:2015yph}, will provide important opportunities for precision studies of gravitational physics with EMRIs~\cite{Gong:2021gvw}.

In recent years, significant progress has been made in high-precision EMRI waveform modeling. 
Advances in black hole perturbation theory and gravitational self-force (GSF) theory have extended the description of orbital evolution beyond the adiabatic approximation to first post-adiabatic (1PA) order~\cite{Hinderer:2008dm,Pound:2021qin}. 
Calculations of gravitational-wave energy fluxes at second order in the mass ratio and the construction of 1PA waveforms have marked important steps in this direction~\cite{Warburton:2021kwk,Wardell:2021fyy}. 
More recently, adiabatic waveform models have been built for circular and eccentric equatorial inspirals around rapidly spinning Kerr black holes~\cite{Khalvati:2024tzz,Chapman-Bird:2025xtd}. 
At 1PA order, waveform-generation frameworks have been developed to incorporate the spin of the secondary on generic Kerr orbits~\cite{Mathews:2025nyb}, alongside gauge-invariant formulations of PA dynamics~\cite{Lewis:2025ydo}. 
Progress toward second-order self-force calculations in Kerr spacetime has also been made through the construction of the first-order metric perturbations required for such calculations~\cite{Leather:2026gnc}.
Beyond waveform modeling, EMRIs have been widely studied as probes of the spacetime geometry around massive black holes, providing opportunities to test the Kerr hypothesis and the black hole no-hair theorem~\cite{Ryan:1995wh,Barack:2006pq}. 
They have also been used to investigate how astrophysical environments surrounding massive black holes affect orbital evolution~\cite{Gair:2012nm,Barausse:2014tra,Cole:2022yzw,Dyson:2025dlj,Dai:2023cft,Zhao:2024bpp}.
At the same time, searching for additional fundamental fields with EMRIs has become an important research direction. 
In theories of gravity with additional scalar degrees of freedom, previous studies have shown that a scalar charge carried by the secondary compact object can modify the orbital evolution through additional scalar radiation, leaving potentially measurable phase corrections in the gravitational-wave signal~\cite{Maselli:2020zgv,Maselli:2021men}. 
Subsequent studies have extended the analysis beyond circular orbits to eccentric and inclined orbits in Kerr spacetime, as well as the effects of massive scalar fields~\cite{Guo:2022euk,Barsanti:2022ana,Barsanti:2022vvl,DellaRocca:2024pnm,Zhang:2022rfr,Zi:2025lio,Zi:2026cwm}. 
Recent calculations have further extended scalar radiation fluxes to generic bound orbits in Kerr spacetime~\cite{Gliorio:2026yvh}, and full Bayesian parameter estimation has been performed to assess the prospects for measuring scalar charges~\cite{Speri:2024qak}. 
In parallel, a self-force framework for incorporating PA corrections in scalar-tensor theories of gravity has been developed~\cite{Spiers:2023cva}. 
Most recently, a waveform model combining a 1PA gravitational sector with leading-order scalar effects has been constructed, providing the first self-force-based model of scalar-charged inspirals that includes PA orbital evolution. 
The analysis showed that neglecting 1PA gravitational contributions primarily introduces biases in the intrinsic binary parameters, while measurements of the scalar charge remain robust over the range of mass ratios considered~\cite{Barsanti:2026ulr}.
EMRIs have also been investigated as probes of vector fields.
In particular, studies of bumblebee gravity and scalar–tensor–vector gravity have shown that deviations of the spacetime of the central black hole from Kerr can leave imprints on the orbital evolution and gravitational-wave signal \cite{Liang:2022gdk,Long:2026dcb,Qiao:2024gfb}.
Complementary studies have examined additional radiation from a vector charge carried by the secondary, and the distinguishability of scalar and vector effects \cite{Zhang:2023vok,Zhang:2024ogc,Zi:2024lmt,Zi:2025jxy}.

Beyond orbital dynamics and gravitational radiation in vacuum, interactions between compact objects and surrounding matter fields are another important aspect of EMRI sciences. 
Previous studies have shown that torques exerted by accretion disks, gas drag, and dynamical friction due to dark matter can modify the orbital evolution and leave potentially measurable phase corrections in the gravitational-wave signal~\cite{Kocsis:2011dr,Barausse:2014tra,Yunes:2011ws,Macedo:2013qea,Eda:2013gg,Speri:2022upm}.
Recent studies have also investigated EMRIs embedded in ultralight scalar clouds within a relativistic framework, calculating the scalar radiation generated by perturbations of the cloud induced by the secondary, the associated dynamical friction, and corrections to the spacetime geometry influenced by the cloud~\cite{Brito:2023pyl,Duque:2023seg,Li:2025ffh,Keijzer:2026vul,Xu:2026aic}. 
Studying these interactions can help reveal the distribution and dynamics of matter around massive black holes and distinguish astrophysical environmental effects from possible signatures of new physics. 
Neglecting environmental effects in gravitational-wave data analysis could lead to apparent deviations from GR~\cite{Speri:2022upm,Cole:2022yzw}. 
However, compared with waveform modeling in vacuum Kerr spacetime, the accurate description of matter-field dynamics and its mutual interaction with the secondary compact object remains less developed. 
For example, the first self-consistent, fully relativistic calculation of the perturbation induced by an orbiting secondary in the environment of a Kerr black hole has only recently been carried out for circular equatorial orbits in a scalar cloud~\cite{Dyson:2025dlj}. 
A framework for incorporating the effects of dark matter on the background spacetime into 1PA waveform modeling has also recently been developed~\cite{Rahman:2025mip}.
In this context, the interaction between a scalar field and the secondary compact object (scalar-body interaction) provides a well-motivated case for further study. 
Unlike the astrophysical environments discussed above, where matter fields surround the central black hole, the scalar field considered here is sourced by the scalar charge of the secondary itself. 
The relevant scalar charge is determined by the underlying gravitational theory and the properties of the secondary, without requiring a specific model for astrophysics. 
In theories of gravity with additional scalar degrees of freedom, the scalar charge of the secondary can not only generate additional scalar radiation but also modify its motion through local coupling to the scalar field. 
Studying this interaction therefore offers an opportunity to better understand how additional fundamental fields affect orbital dynamics in the strong-field regime and helps improve the modeling of EMRI waveforms for testing gravity theories.

A more complete description of the scalar-body interaction requires accounting for the backreaction of the scalar field on the motion of the secondary, known as the scalar self-force (SSF)~\cite{Quinn:2000wa}. 
After regularization, the regular part of the scalar field sourced by the secondary acts on itself and modifies its equation of motion~\cite{Detweiler:2002mi}. 
The SSF contains both dissipative effects associated with radiative losses and conservative effects that modify the orbital frequency and binding energy. 
It is therefore an important ingredient in describing how a scalar charge affects orbital dynamics. 
Moreover, the rest mass of a scalar-charged particle is not generally conserved, and its evolution is governed by the variation of the regular scalar field along the worldline~\cite{Quinn:2000wa}. 
This provides the basis for the effective-mass correction considered below.
Considerable progress has been made in calculating the SSF. 
Warburton and Barack performed the first systematic calculation of the SSF for circular equatorial orbits in Kerr spacetime~\cite{Warburton:2010eq}. 
They found that the conservative radial component depends strongly on the spin of the central black hole and can change from repulsive to attractive. 
For prograde orbits, the conservative radial SSF is attractive at radii larger than a spin-dependent critical radius $r_{\rm c}(a)$, and repulsive at smaller radii. 
In contrast, it remains repulsive for retrograde orbits and in Schwarzschild spacetime~\cite{Warburton:2010eq}. 
Earlier calculations in Schwarzschild spacetime had determined the conservative SSF corrections to the orbital frequency and the innermost stable circular orbit (ISCO)~\cite{Diaz-Rivera:2004nim}. 
The corresponding ISCO corrections in Kerr spacetime were subsequently calculated in Ref.~\cite{Warburton:2011hp}. 
Subsequent studies extended SSF calculations to eccentric equatorial and inclined circular orbits in Kerr spacetime~\cite{Warburton:2011hp,Warburton:2014bya,Thornburg:2016msc}, and eventually to generic bound orbits. 
The effects of the SSF during orbital resonances have also been investigated, revealing that the conservative SSF contributes to the secular evolution of the Carter constant during resonances~\cite{Nasipak:2019hxh,Nasipak:2021qfu,Nasipak:2022xjh}. 
For nearly extremal Kerr black holes, the near-horizon conformal symmetry has enabled semianalytical calculations of the SSF along corotating equatorial orbits~\cite{Compere:2019wfw}. 
Fully self-consistent orbital evolutions incorporating the complete SSF have also been achieved in Schwarzschild spacetime~\cite{Diener:2011cc}.
Despite these advances, existing studies of scalar-charge measurements with EMRIs have primarily focused on the orbital decay driven by additional scalar radiation. 
Even in the recent scalar-charge waveform model incorporating 1PA gravitational corrections, the scalar sector is treated only at leading order~\cite{Barsanti:2026ulr}. 
How the conservative SSF and the associated correction to the effective mass of the secondary jointly affect the long-term orbital evolution and gravitational-wave phase therefore remains an open question. 
This motivates incorporating both effects into a consistent description of orbital dynamics in Kerr spacetime and assessing their impact on gravitational-wave modeling and scalar-charge measurements.

In this work, we investigate the dynamical interaction between a scalar field and a secondary compact object in Kerr spacetime, focusing on the effects of the conservative SSF on EMRI orbital evolution and gravitational-wave signals. 
Previous studies of scalar-charge detectability have primarily described this interaction through the additional energy flux carried by the scalar radiation, while the conservative backreaction of the scalar field on the secondary has not yet been fully incorporated into inspiral waveform models~\cite{Maselli:2020zgv,Maselli:2021men,Barsanti:2026ulr}, although a theoretical framework for including these effects at 1PA order has been developed~\cite{Spiers:2023cva}. 
Within the two-timescale expansion~\cite{Hinderer:2008dm,Pound:2021qin}, scalar radiation contributes to the leading-order adiabatic phase through orbital energy loss, whereas the conservative SSF enters the PA phase by modifying the orbital frequency and binding energy. 
To investigate these effects, we consider prograde circular equatorial orbits in Kerr spacetime. 
We incorporate the regularized conservative radial SSF and the associated effective-mass correction into the orbital dynamics, together with the conservative GSF and the gravitational and scalar radiation fluxes, to construct a unified inspiral model. 
We then calculate the effects of the conservative SSF on the orbital frequency, binding energy, and accumulated gravitational-wave phase. 
We then employ an eleven-parameter Fisher information matrix incorporating the two-channel LISA response to estimate the precision of scalar-charge measurements, and further evaluate the waveform faithfulness to quantify the contribution of the conservative SSF to waveform modeling.

Consistent with the findings of Warburton and Barack~\cite{Warburton:2010eq}, our calculations show that the conservative radial SSF depends strongly on the spin of the central black hole and can change from outward to inward as the spin increases. 
However, the direction of the local self-force does not directly determine the sign of the accumulated gravitational-wave dephasing. 
The dephasing induced by the conservative SSF scales approximately with the square of the scalar coupling parameter, $d$, and increases with the spin of the central black hole. 
This behavior arises because the conservative scalar interaction modifies not only the orbital frequency through the radial force but also the orbital binding energy through the effective-mass correction. 
Both contributions determine the resulting phase evolution. 
We find that, within the energy prescription adopted in this work, the effective-mass correction makes the larger contribution to the accumulated dephasing. 
The total conservative dephasing increases steadily with the primary spin, with its coefficient growing by nearly an order of magnitude from the Schwarzschild limit to the near-extremal Kerr regime. 
These dynamical corrections leave an imprint on the gravitational-wave signal, allowing us to investigate the observable consequences of the scalar interaction. 
Our Fisher-matrix analysis shows that EMRIs with a rapidly spinning central black hole provide stronger sensitivity to additional scalar degrees of freedom, with the precision of scalar-charge measurements primarily determined by the long-term phase accumulation induced by scalar radiation. 
Although the conservative SSF is not the dominant contribution to scalar-charge measurements, it still produces additional corrections to the gravitational waveform. 
By comparing waveforms with and without the conservative SSF, we find that, after maximizing over relative time and constant phase shifts, the waveform unfaithfulness in the small-scalar-charge limit approximately follows $1-\mathcal F\propto d^4$, consistent with the $d^2$ scaling of the conservative phase correction. 
For fixed values of the other parameters, the minimum value of $d$ (denoted as $d_{\min}^{F}$) with which the waveform can be distinguished from the reference waveform decreases with increasing signal-to-noise ratio (SNR), scaling as $d_{\min}^{F}\propto\rho^{-1/2}$.
This result quantifies the effect of the conservative scalar interaction on waveform matching and provides a basis for assessing its importance in future high-SNR EMRI observations. 

The remainder of this paper is organized as follows. 
In Sec.~\ref{sec:model}, we introduce the theoretical model and perturbative expansion. 
Sections~\ref{sec:gravsector} and~\ref{sec:scalarsector} present the perturbation equations and self-force calculations in the gravitational and scalar sectors, respectively. 
In Sec.~\ref{sec:coupled}, we construct the coupled orbital dynamics incorporating gravitational and scalar effects. 
Section~\ref{sec:results} examines the properties of the conservative SSF and the resulting accumulated gravitational-wave dephasing. 
In Sec.~\ref{sec:pe}, we evaluate the precision of scalar-charge measurements and the impact of the conservative SSF on waveform matching. Finally, Sec.~\ref{sec:discussion} summarizes our main results and discusses the applicability and limitations of the model. 
Throughout this paper, we adopt geometrized units with $G=c=1$.

\section{Model}
\label{sec:model}

\subsection{Action and skeletonization}
\label{sec:action}

We adopt the scalar-tensor EMRI model of Maselli \emph{et al.}~\cite{Maselli:2020zgv,Maselli:2021men} with the action
\begin{equation}\label{eq:action}
	S=\int d^{4}x\,\frac{\sqrt{-g}}{16\pi}\Big(R-\tfrac12 g^{\alpha\beta}\partial_{\alpha}\varphi\,\partial_{\beta}\varphi\Big)\;+\;\alpha\,S_{c}[g,\varphi]\;-\;\int_{\gamma}m(\varphi)\,ds,
\end{equation}
where $R$ is the Ricci scalar and $\varphi$ is a real, massless scalar field. 
The term $\alpha S_c$ describes a nonminimal scalar-curvature coupling, with $\alpha$ having dimension of (mass)$^n$ and $n\ge2$. 
This coupling can endow compact objects with a scalar charge.

The last term is the skeletonized action for the secondary~\cite{Eardley:1975fgi}. 
In this approximation, the secondary is modeled as a point particle moving along the worldline $\gamma$ with an effective mass $m(\varphi)$ that depends on the local scalar field. 
We denote the worldline coordinates by $y^\alpha$, and the proper line element by $ds=\sqrt{-g_{\alpha\beta}dy^\alpha dy^\beta}$. 
The mass evaluated on the background scalar field is $\mu=m(\varphi_0)$. 
The field dependence of $m(\varphi)$ gives rise to an additional force, so the particle needs not follow a geodesic of the background metric.
The scalar perturbation sourced by the particle backreacts on its motion through dissipative effects that change the orbital constants and conservative effects thus modifying the instantaneous dynamics.

Varying Eq.~\eqref{eq:action} with respect to the metric and scalar field gives
\begin{align}
	& G_{\alpha\beta}=T^{\rm scal}_{\alpha\beta}+\alpha T^{c}_{\alpha\beta}+8\pi\,T^{\rm p}_{\alpha\beta} ,\label{eq:einstein}\\
	& \Box\varphi+\frac{16\pi\alpha}{\sqrt{-g}}\frac{\delta S_{c}}{\delta\varphi}=16\pi\int m'(\varphi)\,\frac{\delta^{(4)}(x-y(\tau))}{\sqrt{-g}}\,d\tau ,\label{eq:scalareq}
\end{align}
where $T^{\rm scal}_{\alpha\beta}=\tfrac12\partial_{\alpha}\varphi
\partial_{\beta}\varphi-\tfrac14 g_{\alpha\beta}(\partial\varphi)^{2}$,
$T^{c}_{\alpha\beta}=-\tfrac{16\pi}{\sqrt{-g}}\,\delta S_{c}/
\delta g^{\alpha\beta}$, and the point-particle stress-energy tensor is
\begin{align}\label{eq:Tp}
	T^{\rm p}_{\alpha\beta}=\mu\int u_{\alpha}u_{\beta}\,\frac{\delta^{(4)}(x-y(\tau))}{\sqrt{-g}}\,d\tau .
\end{align}
Here $\mu\equiv m(\varphi_0)$ and $\varphi_0$ is the background scalar-field value at the secondary.

The scalar charge of the secondary is defined by its near-zone field.
In a local inertial frame near the secondary, Eq.~\eqref{eq:scalareq} reduces to the flat-space Poisson equation $\nabla^2\varphi=16\pi m'(\varphi_0)\delta^{(3)}(\tilde{\bm x})$. 
Its solution is $\varphi=\varphi_0-4m'(\varphi_0)/\tilde r$, where $\tilde r$ is the distance from the secondary.  
We define the dimensionless scalar charge $d$ by writing the near-zone field as
\begin{align}\label{eq:nearzone}
	\varphi\simeq\varphi_{0}+\frac{\mu d}{\tilde r}+\mathcal{O}(\tilde r^{-2}).
\end{align} 
Matching the coefficients of $1/\tilde r$ gives
\begin{align}\label{eq:mprime}
	m'(\varphi_{0})=-\frac{\mu d}{4}.
\end{align}
At the perturbative order considered here, the scalar response of the secondary is thus characterized by its mass $\mu$ and dimensionless charge $d$.
The charge measures the effective coupling of the compact object to the scalar field and ultimately is determined from the black hole or stellar solution under consideration. 
Although we treat $d$ as an effective parameter in the EMRI dynamics, its allowed range is constrained by the existence and regularity of the corresponding compact object solutions.

We expand the metric and scalar field in powers of the mass ratio $\epsilon\equiv\mu/M$ as
\begin{align}\label{eq:expansion}
	g_{\alpha\beta}=g^{(0)}_{\alpha\beta}+ h^{(1)}_{\alpha\beta}+h^{(2)}_{\alpha\beta}+\mathcal O(\epsilon^3),\qquad
	\varphi=\varphi^{(0)}+\varphi^{(1)}+\varphi^{(2)}+\mathcal O(\epsilon^3)
\end{align}
and define the dimensionless coupling $\zeta=\alpha/M^n=\epsilon^n(\alpha/\mu^n)$. 
Astrophysical constraints on compact objects imply $\alpha/\mu^n\lesssim\mathcal{O}(1)$~\cite{Maselli:2021men}.
For a massive primary, the coupling thus scales as $\zeta\sim\epsilon^n$, with $\zeta\lesssim10^{-8}$ for $n\ge2$ and $\epsilon\lesssim10^{-4}$. 
The curvature coupling therefore gives a negligible correction to the background on the order of $\alpha T^c\sim\zeta G_{\alpha\beta}$. 
Its contribution to the scalar equation, $\alpha\,\delta S_c/\delta\varphi\sim\zeta\Box\varphi$, is suppressed by the same factor. 
The no-hair conditions require the background scalar field to be constant, $\varphi^{(0)}=\varphi_0=\text{constant}$. 
The scalar stress-energy tensor is then quadratic in the perturbation and does not contribute at first order.

The background is thus described by the stationary, axisymmetric Kerr vacuum solution. 
At first order, the gravitational sector reduces to GR perturbations of Kerr spacetime, and the scalar sector is governed by a linear wave equation. 
The corresponding field equations are
\begin{align}
	& G_{\alpha \beta}\big[h^{(1)}\big]=8\pi T_{\alpha \beta}^{\mathrm{p}(1)}=8 \pi \mu \int u_{\alpha}u_{\beta}\frac{\delta^{(4)}\left(x-y(\tau)\right)}{\sqrt{-g}} d \tau , \label{eq:GRsource}\\
	& \Box_{\rm Kerr}\,\varphi^{(1)}=-4\pi\mu d \int\frac{\delta^{(4)}(x-y(\tau))}{\sqrt{-g}}\,d\tau .\label{eq:scalarsource}
\end{align}
Although the field equations decouple, the two sectors remain coupled through the orbital motion of the secondary, which experiences both self-forces.

\subsection{Background geometry, geodesic orbits, and self-force expansion}
\label{sec:kerr}

In Boyer-Lindquist coordinates, the Kerr metric takes the form
\begin{align}\label{eq:kerrmetric}
	ds^{2}=&-\Big(1-\frac{2Mr}{\Sigma}\Big)dt^{2}-\frac{4Mar\sin^{2}\theta}{\Sigma}\,dt\,d\phi+\frac{\Sigma}{\Delta}dr^{2}+\Sigma\,d\theta^{2}\\
	&+\Big(r^{2}+a^{2}+\frac{2Ma^{2}r\sin^{2}\theta}{\Sigma}\Big)\sin^{2}\theta\,d\phi^{2} ,
\end{align}
where $\Delta=r^2-2Mr+a^2$, $\Sigma=r^2+a^2\cos^2\theta$, and $\sqrt{-g}=\Sigma\sin\theta$.
Here $M$ and $a=J/M$ denote the mass and spin parameter of the central black hole, respectively, with $J$ being its angular momentum.
The horizons lie at the roots $r_\pm=M\pm\sqrt{M^2-a^2}$ of $\Delta=0$, which satisfy $r_++r_-=2M$, $r_+r_-=a^2$, and $r_+^2+a^2=2Mr_+$. 
The angular velocity of the event horizon is $\Omega_H=a/(2Mr_+)$. 
The corresponding tortoise coordinate is
\begin{align}\label{eq:tortoise}
	r_{*}=r+\frac{2Mr_{+}}{r_{+}-r_{-}}\ln\frac{r-r_{+}}{2M}
-\frac{2Mr_{-}}{r_{+}-r_{-}}\ln\frac{r-r_{-}}{2M} ,
\end{align}
with $r_* \to -\infty$ at the event horizon and $r_*\to+\infty$ at spatial infinity.

We consider prograde quasicircular inspirals in the equatorial plane. 
At leading order, the orbital frequency, specific energy, and specific angular momentum for circular geodesics are~\cite{Bardeen:1972fi}
\begin{align}
	& \Omega_{\rm geo}(r)=\frac{M^{1/2}}{r^{3/2}+aM^{1/2}},\label{eq:Omegageo}\\
	& E_{\rm geo}(r)=\frac{r^{3/2}-2Mr^{1/2}+aM^{1/2}}{r^{3/4}\big(r^{3/2}-3Mr^{1/2}+2aM^{1/2}\big)^{1/2}},\\
	& L_{\rm geo}(r)=\frac{M^{1/2}\big(r^{2}-2aM^{1/2}r^{1/2}+a^{2}\big)}{r^{3/4}\big(r^{3/2}-3Mr^{1/2}+2aM^{1/2}\big)^{1/2}}.\label{eq:EL}
\end{align}
For a general circular orbit in the equatorial plane, the four-velocity is $u^\alpha=u^t(1,0,0,\Omega)$. 
Its normalization fixes $u^t$, and the specific energy and angular momentum are expressed in terms of $u^t$ as
\begin{align}\label{eq:metricform}
	u^{t}=\big[-(g_{tt}+2\Omega g_{t\phi}+\Omega^{2}g_{\phi\phi})\big]^{-1/2}, \quad
	E=-(g_{tt}+\Omega g_{t\phi})u^{t},\quad
	L=(g_{t\phi}+\Omega g_{\phi\phi})u^{t}.
\end{align}

Along the sequence of circular geodesics, the ISCO is located by imposing $dE_{\rm geo}/dr=0$. 
Its radius is
\begin{align}\label{eq:isco}
	\rISCO=M\big[3+Z_{2}-\sqrt{(3-Z_{1})(3+Z_{1}+2Z_{2})}\big] ,
\end{align}
where $Z_1=1+(1-a^2/M^2)^{1/3}[(1+a/M)^{1/3}+(1-a/M)^{1/3}]$ and $Z_2=\sqrt{3a^2/M^2+Z_1^2}$. 
Equation~\eqref{eq:isco} applies in the geodesic limit.  
Conservative self-forces shift both the binding energy and the boundary of stable circular motion, with gravitational and scalar corrections entering at orders $\mathcal{O}(\epsilon)$ and $\mathcal{O}(\epsilon d^2)$, respectively. 
Sufficiently close to the ISCO, the adiabatic and PA expansions break down, and the inspiral solution must be matched to a description of the transition to plunge~\cite{Ori:2000zn}. 
We terminate the evolutions before they reach this region, following the prescription in Sec.~\ref{sec:results}.

In the adiabatic description, the inspiral proceeds through a slowly evolving sequence of circular orbits. 
The worldline for an instantaneous orbit of radius $r_0$ is $y^\alpha(\tau)=(t(\tau),r_0,\pi/2,\phi(\tau))$, with $r_0$ evolving on the radiation reaction timescale. 
For a quasi-circular orbit, the dominant quadrupolar gravitational-wave mode, characterized by the angular-harmonic indices $\ell=2$ and $m= 2$, has angular frequency $\omega_{\rm GW}\simeq2\Omega$.

The circular geodesics provide the leading-order trajectories for the self-force calculation. 
For $\epsilon=\mu/M\ll1$, the equation of motion is
\begin{align}\label{eq:eom}
	\mu\,a^{\alpha}=F^{\alpha}_{\rm GSF}+F^{\alpha}_{\rm SSF}.
\end{align}
The GSF scales as $F_{\rm GSF}=\mathcal{O}(\epsilon^2)$, whereas the SSF scales as $F_{\rm SSF}=\mathcal{O}(\epsilon^2d^2)$ and vanishes as $d\to0$.  
At first order in the self-force expansion, both forces are evaluated along the leading-order geodesic. 
Their mutual coupling produces higher-order corrections in the mass ratio that we do not retain.

We retain first-order self-force effects in both the gravitational and scalar sectors. The waveform model includes:
\begin{enumerate}
\item the adiabatic gravitational fluxes $\Edot_{\rm grav}$ obtained from the Teukolsky equation in Kerr spacetime (Sec.~\ref{sec:gravsector});
\item the adiabatic scalar fluxes $\Edot_{\rm scal}=\mathcal{O}(q^2)$ (Sec.~\ref{sec:scalarsector});
\item the first-order conservative GSF inferred from Detweiler's redshift invariant~\cite{Detweiler:2008ft,LeTiec:2011ab} and the first law (Sec.~\ref{sec:gravsector});
\item the first-order conservative SSF, including the radial force and the effective mass correction (Sec.~\ref{sec:scalarsector}).
\end{enumerate}
We neglect the spin of the secondary and omit the second-order dissipative GSF, which contributes to the full 1PA phase alongside the first-order conservative GSF. 
Second-order GSF results are available for quasicircular inspirals in Schwarzschild spacetime~\cite{Pound:2019lzj,Wardell:2021fyy}, with a recent extension to linear order in the primary spin~\cite{Mathews:2025txc}.  
They do not yet provide a complete 1PA model for the rapidly rotating Kerr backgrounds considered here. 
We therefore study the phase difference obtained by adding the conservative SSF to a fixed gravitational baseline. 
At the order considered in the two-timescale expansion (Sec.~\ref{sec:pe}), the individual 1PA corrections contribute linearly to the phase. 
Our principal observable is thus the incremental dephasing $\Delta\phi_{\rm cons}$.

\section{Perturbation theory and self-forces}

\subsection{Gravitational sector}
\label{sec:gravsector}

At the orders considered here, the gravitational sector consists of a Kerr background and perturbations described by standard black hole perturbation theory and GSF theory.
We take the main gravitational inputs from existing Teukolsky and self-force data and summarize the equations needed to relate these inputs to the scalar contributions and identify the PA terms retained in the model.

Direct solution of Eq.~\eqref{eq:GRsource} is complicated by the gauge freedom of metric perturbations on the Kerr spacetime.  
Teukolsky~\cite{Teukolsky:1973ha} showed that Newman-Penrose curvature scalars constructed from the perturbed Weyl tensor satisfy separable master equations. 
To describe gravitational radiation, we use the scalar $\psi_4$ of spin weight $s=-2$ and decompose it as
\begin{align}\label{eq:psi4}
	\psi_{4}=\frac{1}{(r-ia\cos\theta)^{4}}\sum_{lm}\int d\omega\;{}_{-2}R_{lm\omega}(r)\;{}_{-2}S_{lm}(\theta;a\omega)\,e^{im\phi}e^{-i\omega t} .
\end{align}
The angular functions are spin-weighted spheroidal harmonics that satisfy
\begin{multline}\label{eq:angular_s}
	\frac{1}{\sin\theta}\frac{d}{d\theta}
	\biggl(\sin\theta\frac{d\,{}_{s}S}{d\theta}\biggr)
	+\Biggl[-a^{2}\omega^{2}\sin^{2}\theta
	-2a\omega s\cos\theta\\
	-\frac{(m+s\cos\theta)^{2}}{\sin^{2}\theta}
	+s+2am\omega+\lambda^{(s)}_{lm}\Biggr]{}_{s}S=0.
\end{multline}
They reduce to spin-weighted spherical harmonics as $a\omega\to0$, with $\lambda^{(s)}_{lm}\to l(l+1)-s(s+1)$. 
The radial functions satisfy
\begin{align}\label{eq:radial_s}
	\Delta^{-s}\frac{d}{dr}\Big(\Delta^{s+1}\frac{d\,{}_{s}R}{dr}\Big)+\Big[\frac{K^{2}-2is(r-M)K}{\Delta}+4is\omega r -\Lambda^{(s)}_{lm}\Big]{}_{s}R=\mathcal{T}^{(s)}_{lm} ,
\end{align}
where
\begin{align}
	K=(r^{2}+a^{2})\omega-am,\qquad\Lambda^{(s)}_{lm}=\lambda^{(s)}_{lm}-2am\omega+a^{2}\omega^{2}-s(s+1) .
\end{align}
The source $\mathcal{T}^{(s)}_{lm}$ is obtained by projecting the point-particle stress-energy tensor onto a Newman-Penrose tetrad~\cite{Teukolsky:1973ha}. 
Explicit expressions for circular equatorial orbits are given in Ref.~\cite{Hughes:1999bq}.

The retarded boundary conditions require purely ingoing waves at the horizon and purely outgoing waves at infinity. 
Matching the corresponding homogeneous solutions across the particle source by means of Green's function yields the asymptotic amplitudes $Z^\infty_{lm}$ and $Z^H_{lm}$. 
The former determines the far-zone gravitational waveform, and the two amplitudes determine the energy fluxes at infinity and through the horizon, respectively.

The metric perturbation also affects the motion of the secondary. 
The Detweiler--Whiting decomposition~\cite{Detweiler:2002mi} splits the retarded metric perturbation into a singular field and a regular field, $h^{\rm ret}=h^S+h^R$. 
The singular field $h^S$ captures the local singular behavior near the particle, while the smooth regular field $h^R$ determines the self-force. 
Equivalently, the particle follows a geodesic of the effective metric $g^{(0)}+h^R$. 
The corresponding equation of motion is the Mino-Sasaki-Tanaka-Quinn-Wald (MiSaTaQuWa) equation~\cite{Mino:1996nk,Quinn:1996am},
\begin{align}\label{eq:misataquwa}
	\frac{Du^{\alpha}}{d\tau}=-\tfrac12\big(g^{\alpha\beta}+u^{\alpha}u^{\beta}\big)\big(2\nabla_{\gamma}h^{R}_{\beta\delta}-\nabla_{\beta}h^{R}_{\gamma\delta}\big)u^{\gamma}u^{\delta}\equiv\frac{1}{\mu}F^{\alpha}_{\rm GSF} .
\end{align}
Expanding the regular field as $h^R=\epsilon h^{R(1)}+\epsilon^2 h^{R(2)}+\dots$ gives the corresponding force expansion $F_{\rm GSF}=\epsilon F^{(1)}_{\rm GSF}+\epsilon^2 F^{(2)}_{\rm GSF}+\dots$. 
The sum over retarded field modes diverges at the particle and must be regularized. 
Mode-sum regularization removes this divergence by subtracting the known large-$l$ behavior of the singular field~\cite{Barack:1999wf}. 
We use an analogous procedure for the SSF below.

The behavior of the regular field under time reversal determines its decomposition into conservative and dissipative parts,
\begin{align}\label{eq:consdiss}
	h^{R}_{\rm cons}=\tfrac12\big(h^{\rm ret}+h^{\rm adv}\big)^{R},\qquad h^{R}_{\rm diss}=\tfrac12\big(h^{\rm ret}-h^{\rm adv}\big) .
\end{align}
The conservative part modifies the energy-frequency relation for circular orbits and other conservative orbital quantities without causing a secular loss of orbital constants.
The dissipative part drives the secular loss of energy and angular momentum, and can be determined from the radiative fluxes.

For circular orbits, the dissipative GSF satisfies an energy-balance relation with the gravitational flux. 
The asymptotic amplitudes of $\psi_4$ give~\cite{Teukolsky:1974yv,Hughes:1999bq}
\begin{equation}
\Edot^{\infty}_{\rm grav}=\sum_{lm}\frac{|Z^{\infty}_{lm}|^{2}}
{4\pi\omega^{2}},
\qquad
\Edot^{H}_{\rm grav}=\sum_{lm}\frac{\alpha_{lm}\,|Z^{H}_{lm}|^{2}}
{4\pi\omega^{2}},
\qquad \omega=m\Omega ,
\label{eq:gravfluxes}
\end{equation}
where $\alpha_{lm}$ is the Teukolsky-Press horizon absorption factor~\cite{Teukolsky:1974yv}. 
For $\omega<m\Omega_H$, the horizon flux is negative, indicating superradiant extraction of energy and angular momentum from the rotating black hole. 
This effect can contribute appreciably to the total flux for prograde orbits close to a rapidly spinning Kerr black hole.

Two distinct gravitational corrections enter at 1PA. 
The first is the conservative first-order GSF, which modifies the gauge-invariant relation between binding energy and orbital frequency. 
For circular orbits, this correction follows from Detweiler's redshift invariant $z=1/u^t$~\cite{Detweiler:2008ft} and the first law of binary mechanics~\cite{LeTiec:2011ab}. 
Denoting the self-force correction to the redshift by $\dU$, we have
\begin{align}\label{eq:dEGSF}
	\delta E_{\rm GSF}=\mu^{2}\Big[f-\Omega\frac{df}{d\Omega}\Big],\qquad f\equiv-\frac{\dU}{2M(u^{t}_{\rm geo})^{2}}.
\end{align}

The second 1PA contribution comes from the dissipative second-order GSF, which corrects the leading-order gravitational flux. 
The corresponding second-order metric perturbation satisfies
\begin{align}\label{eq:secondorder}
	\delta G_{\alpha\beta}\big[h^{(2)}\big]=8\pi T^{{\rm p}(2)}_{\alpha\beta}-\delta^{2}G_{\alpha\beta}\big[h^{(1)},h^{(1)}\big] ,
\end{align}
where $\delta^2G_{\alpha\beta}$ denotes terms quadratic in the first-order perturbation in the expansion of the Einstein tensor~\cite{Pound:2019lzj,Wardell:2021fyy}. 
In the two-timescale expansion~\cite{Hinderer:2008dm,Miller:2020bft}, both the first-order conservative and second-order dissipative self-forces contribute to the 1PA phase. 
Second-order gravitational-wave energy fluxes have been
computed for quasicircular inspirals in Schwarzschild spacetime, but corresponding results are not yet available for the rapidly spinning Kerr black holes considered here.
We therefore compute the phase difference obtained by adding the conservative SSF to a fixed gravitational model rather than constructing a complete Kerr 1PA waveform.

For the numerical calculations, we use adiabatic gravitational fluxes from the Teukolsky data provided by the FastEMRIWaveforms code~\cite{Chua:2020stf,Katz:2021yft} and cross-check them against independent results of Ref.~\cite{Taracchini:2014zpa}. 
We interpolate the fluxes as functions of the invariant orbital frequency $\ln\Omega$ and evaluate them at the actual forced-orbit frequency. 
For the conservative GSF input $\dU$, we use the spin-exact 8.5 post-Newtonian (PN) expansion of Kavanagh, Ottewill, and Wardell~\cite{Kavanagh:2016idg}, truncated at 6PN in our calculations. 
Comparison with numerical results~\cite{Shah:2012gu,Dolan:2014pja} shows good agreement in weak and moderately strong fields. 
We also take the gravitational mode amplitudes $H_{lm}$ from the Teukolsky module of FastEMRIWaveforms~\cite{Chua:2020stf,Katz:2021yft}. 
We independently compute the scalar field, the SSF and fluxes, the forced circular orbits, and the coupled gravitational and scalar evolution, and carry out the parameter-estimation analysis.

\subsection{Scalar sector}
\label{sec:scalarsector}

Starting from the skeletonized action, we solve for the scalar perturbation sourced by the secondary and use the same solution to determine both the dissipative and conservative contributions to its motion.

We adopt the standard SSF normalization~\cite{Quinn:2000wa} by defining
\begin{align}\label{eq:map}
	\psi=\frac{\varphi^{(1)}}{2},\qquad q=\frac{d\mu}{2} .
\end{align}
The field equation and stress-energy tensor then become
\begin{align}\label{eq:quinn}
	\Box\psi=-4\pi q\int\frac{\delta^{(4)}(x-y)}{\sqrt{-g}}\,d\tau,\qquad T^{\psi}_{\alpha\beta}=\frac{1}{4\pi} \Big[\nabla_{\alpha}\psi\nabla_{\beta}\psi -\tfrac12 g_{\alpha\beta}(\nabla\psi)^{2}\Big] .
\end{align}
This mapping is consistent with the field equation, the SSF, and the normalization of the kinetic term. 
Throughout, we use the $(\psi,q)$ convention and recover the dimensionless charge $d$ through Eq.~\eqref{eq:map}. 
Since the field is linear in $q$, both the self-force and radiative flux scale as $\propto q^2$ or equivalently $\propto d^2$.

The source on an equatorial circular orbit of radius $r_0$ has helical symmetry. We therefore decompose the scalar field as
\begin{align}\label{eq:decomp}
	\psi=\sum_{lm}R_{lm}(r)S_{lm}(\theta)e^{im\phi-i\omega t}, \qquad \omega=m\Omega_{\rm geo}(r_0).
\end{align}
Substitution into the scalar wave equation in Kerr spacetime gives
\begin{align}
	& \frac{1}{\sin\theta}\frac{d}{d\theta}\left(\sin\theta\frac{dS_{lm}}{d\theta}\right)+\left[a^2\omega^2\cos^2\theta-\frac{m^2}{\sin^2\theta}+\lambda_{lm}\right]S_{lm}=0, \label{eq:angular}\\
	& \frac{d}{dr}\left(\Delta\frac{dR_{lm}}{dr}\right)+\left[\frac{K^2}{\Delta}+2ma\omega-a^2\omega^2-\lambda_{lm}\right]R_{lm}=\mathcal T_{lm}\delta(r-r_0), \label{eq:radial}
\end{align}
where $K=(r^2+a^2)\omega-am$. 
These are the $s=0$ forms of the angular and radial equations~\eqref{eq:angular_s} and \eqref{eq:radial_s}.

For a point particle on an equatorial circular orbit, the scalar charge density is
\begin{align}
	\varrho=q\int\frac{\delta^{(4)}(x-y)}{\sqrt{-g}}\,d\tau=\frac{q}{u^{t}r_{0}^{2}}\,\delta(r-r_{0})\,\delta(\cos\theta)\,\delta(\phi-\Omega t) .
\end{align}
Projecting the angular delta function onto the spheroidal-harmonic basis yields
\begin{align}\label{eq:source}
	\mathcal T_{lm}=-\frac{4\pi q}{u^t}S^*_{lm}\left(\frac{\pi}{2}\right).
\end{align}
Because Eq.~\eqref{eq:quinn} describes the first-order scalar field, we evaluate its source, including $\Omega$ and $u^t$, on the zeroth-order worldline given by the circular geodesic.
The worldline shift due to the conservative self-force enters at higher order in the mass ratio. 
We include this shift in the subsequent orbital dynamics without inserting it into the first-order field equation.  

We solve the radial equation with retarded boundary conditions.  
The homogeneous solution $R_H$ is purely ingoing at the event horizon, $R_H\sim e^{-ik_Hr_*}$ with $k_H=\omega-m\Omega_H$, while $R_I$ is purely outgoing at infinity, $R_I\sim e^{i\omega r_*}/r$. 
Using the constant Wronskian $W=\Delta(R_HR_I'-R_H'R_I)$, we obtain the radial modes of the retarded field from the jump condition at the particle,
\begin{align}
	R_{lm}(r)=\frac{\mathcal T_{lm}}{W}R_H(r_<)R_I(r_>),
\end{align}
with corresponding amplitudes at infinity and at the horizon,
\begin{align}\label{eq:green}
	C^\infty_{lm}=\frac{\mathcal T_{lm}R_H(r_0)}{W},\qquad
	C^H_{lm}=\frac{\mathcal T_{lm}R_I(r_0)}{W}.
\end{align}
The regular part of this solution near the particle determines the SSF, while its asymptotic behavior determines the radiative fluxes.

The self-force calculation requires removing the local singular part of the retarded field.  
The Detweiler-Whiting decomposition, $\psi^{\rm ret}=\psi^S+\psi^R$, separates the singular field $\psi^S$, which contains the point-particle singularity, leaving the regular field $\psi^R$, which is smooth on the worldline.
Varying the skeletonized action with respect to the worldline yields
\begin{align}\label{eq:ssf}
	F^{\alpha}_{\rm SSF}=q\big(g^{\alpha\beta}+u^{\alpha}u^{\beta}\big)\nabla_{\beta}\psiR ,\qquad
	\frac{dm}{d\tau}=-q\,u^{\beta}\nabla_{\beta}\psiR ,\qquad
	m=\mu-q\psiR.
\end{align}
The gradient of the regular field therefore generates the SSF, while the field itself modifies the effective mass of the secondary. 
On an exactly circular orbit, the regular field shares the helical symmetry, $(\partial_t+\Omega\partial_\phi)\psiR=0$, so $dm/d\tau=0$. 
The mass correction thus remains constant along a given circular orbit.
The radial component $F_r^{\rm SSF}=q\partial_r\psiR$ gives the conservative SSF, while the dissipative temporal and azimuthal components account for the secular losses of orbital energy and angular momentum.

The sum over modes of $\psi^{\rm ret}$ diverges at the particle.  
Standard mode-sum regularization~\cite{Barack:1999wf,Barack:2002mha} uses the large-$j$ behavior of the spherical-harmonic modes of the local singular field,
\begin{align}\label{eq:regparams}
	\partial_{r}\psi^{S,\,j\pm}(r_{0})=\pm A_{r}\,L+B_{r}+\frac{C_{r}}{L}+\mathcal{O}(L^{-2}),\qquad 
	L\equiv j+\tfrac12 .
\end{align}
For the radial SSF considered here, $C_r=0$. 
Averaging the one-sided radial derivatives cancels the direction-dependent $A_rL$ terms. 
The regularized mode sums are then
\begin{align}
	\partial_{r}\psiR=\sum_{j=0}^{\infty}\big[\overline{\partial_{r}\psi}^{\,j}(r_{0})-B_{r}\big] ,\qquad
	\psiR=\sum_{j=0}^{\infty}\big[\psi^{{\rm ret},j}(r_{0})-B_{\psi}\big].
\label{eq:modesum}
\end{align}
These subtractions yield the regular field that enters the equations of motion when the regularization parameters and residual finite terms are chosen consistently with the local singular-field expansion.

In Kerr spacetime, the field equation is separable in spheroidal harmonics $S_{lm}$, whereas mode-sum regularization uses spherical-harmonic modes labeled by $j$. 
We therefore change basis before regularization. 
Expanding $S_{lm}(\theta)=\sum_jb_j^{(lm)}Y_{jm}(\theta)$, we recombine the spheroidal modes at the particle's position as
\begin{align}
	\psi^{j}(r_{0})=\sum_{l}\sum_{m}R_{lm}(r_{0})\, b^{(lm)}_{j}\,Y_{jm}(\tfrac\pi2),\qquad
	b^{(lm)}_{j}=\langle Y_{jm}|S_{lm}\rangle ,
\label{eq:project}
\end{align}
The radial derivative is transformed in the same way. 

The asymptotic amplitudes of the same field solution determine the scalar radiative fluxes. 
Integrating the scalar stress-energy flux at infinity and through the event horizon and using the $m\leftrightarrow-m$ symmetry of a real scalar field gives
\begin{align}\label{eq:scalarfluxes}
	\Edot^{\infty}_{\rm scal}=\frac{1}{2\pi}\sum_{l=0}^{\infty}\sum_{m=1}^{l}\omega^{2}\big|C^{\infty}_{lm}\big|^{2},\qquad
	\Edot^{H}_{\rm scal}=\frac{1}{2\pi}\sum_{l=0}^{\infty}\sum_{m=1}^{l}(r_{+}^{2}+a^{2})\,\omega\,k_{H}\,\big|C^{H}_{lm}\big|^{2}.
\end{align}
The total scalar flux is $\Edot_{\rm scal}=\Edot^\infty_{\rm scal}+\Edot^H_{\rm scal}$. 
For $k_H<0$, the horizon contribution is negative, corresponding to superradiant extraction of rotational energy from the Kerr black hole.
Since $C^\infty_{lm}$ and $C^H_{lm}$ are both linear in $q$, the scalar flux scales as $\Edot_{\rm scal}\propto q^2\propto d^2$.

The dissipative self-force and radiative flux describe the same scalar-particle interaction locally and asymptotically, respectively.
For a circular orbit, the orbit-averaged energy balance is $-\frac{dE}{dt}=\frac{F_t^{\rm diss}}{u^t}=\Edot^\infty_{\rm scal}+\Edot^H_{\rm scal}$. 
The part of the retarded field that is antisymmetric under time reversal thus governs secular dissipation, while the time-symmetric regular field modifies the conservative dynamics through $\psi^R$ and $\partial_r\psi^R$.
The scalar calculation supplies three inputs for the orbital dynamics:
the regular field $\psi^R(r)$ determines the effective mass correction, its radial derivative $\partial_r\psi^R(r)$ determines the conservative radial force, and the flux $\Edot_{\rm scal}(r)$ gives the adiabatic energy loss to scalar radiation.

\section{Coupled orbital dynamics}
\label{sec:coupled}

We now combine the conservative self-forces and radiative fluxes from the gravitational and scalar sectors along a single inspiraling worldline.
In the quasicircular approximation, dissipative effects drive slow inward motion on the radiation-reaction timescale, while conservative effects shift each instantaneous circular geodesic to a forced circular orbit. 
Both sectors therefore enter the dynamics through the orbital frequency, binding energy, and total radiative flux.

\subsection{Forced circular orbits and conservative self-forces}
\label{sec:forced}

At the first order in self-force expansion, the equation of motion for the secondary is
\begin{align}\label{eq:force}
	\mu a^\alpha=F^\alpha_{\rm GSF}+F^\alpha_{\rm SSF}.
\end{align}
The GSF and SSF, defined in Eqs.~\eqref{eq:misataquwa} and \eqref{eq:ssf}, respectively, are both evaluated along the leading-order circular geodesic and added linearly at this order.
Mixed terms arising from coupling between the first-order perturbations enter at higher order in the mass ratio and are neglected.

For an equatorial circular orbit with $u^\alpha=u^t(1,0,0,\Omega)$, the radial component of the four-acceleration is
\begin{align}\label{eq:ar}
	a^{r}=(u^{t})^{2}\big[\Gamma^{r}_{tt}+2\Omega\Gamma^{r}_{t\phi}+\Omega^{2}\Gamma^{r}_{\phi\phi}\big] .
\end{align}
Using the equatorial components of the Kerr metric, we obtain
\begin{align}\label{eq:arexplicit}
	a^r=(u^t)^2\frac{\Delta}{r^4}\left[M-2Ma\Omega-\Omega^2(r^3-Ma^2)\right].
\end{align}
Setting $a^r=0$ recovers the prograde geodesic frequency $\Omega_{\rm geo}=M^{1/2}/(r^{3/2}+aM^{1/2})$.

In the presence of a small conservative radial force, we write $\Omega=\Omega_{\rm geo}+\delta\Omega$. 
Expanding Eq.~\eqref{eq:arexplicit} to the first order of $\Omega_{\rm geo}$ gives
\begin{align}
	a^r=-\frac{2M^{1/2}(u^t_{\rm geo})^2\Delta}{r^{5/2}}\delta\Omega .
\end{align}
For a circular orbit, the scalar contribution to the radial equation comes entirely from the conservative radial force, $F^r_{\rm SSF}=qg^{rr}\partial_r\psi^R=q\Delta\partial_r\psi^R/r^2$. 
The radial component of Eq.~\eqref{eq:force} therefore gives
\begin{align}
	-\frac{2M^{1/2}\mu(u^t_{\rm geo})^{2}\Delta}{r^{5/2}}\,\delta\Omega=F^{r}_{\rm GSF}+q\frac{\Delta}{r^{2}}\partial_{r}\psiR .
\end{align}
The scalar and gravitational frequency shifts are thus
\begin{align}\label{eq:dOmega}
	\delta\Omega_{\rm SSF}(r)=-\frac{\sqrt r}{2M^{1/2}}\,\frac{q\,\partial_{r}\psiR/\mu}{\big(u^{t}_{\rm geo}\big)^{2}} ,\qquad
	\delta\Omega_{\rm GSF}(r)=-\frac{r^{5/2}}{2M^{1/2}\Delta}\,\frac{F^r_{\rm GSF}/\mu}{\big(u^{t}_{\rm geo}\big)^{2}} .
\end{align}
The total forced-orbit frequency is
\begin{align}\label{eq:Omegatotal}
	\Omega(r)=\Omega_{\rm geo}(r)+\delta\Omega_{\rm GSF}(r)+\delta\Omega_{\rm SSF}(r)+\mathcal{O}(\text{2PA}) .
\end{align}

Conservative self-forces also modify the binding energy of circular orbits. 
The particle energy associated with the background timelike Killing vector is
\begin{align}\label{eq:energyW}
	E=-m\,u_{t}=m\,W, \qquad
	W\equiv-(g_{tt}+\Omega g_{t\phi})\,u^{t}>0,
\end{align}
where $m$ includes the effective mass correction due to the local regular scalar field in Eq.~\eqref{eq:ssf}. 
We treat the conservative gravitational and scalar corrections separately because they modify the orbital energy through different mechanisms.

In the scalar sector, the scale separation established in Sec.~\ref{sec:action} implies that the scalar perturbation leaves the background metric unchanged at the order considered.
The scalar correction is therefore evaluated in Kerr geometry. 
The regular field changes the effective mass of the secondary, and the radial self-force modifies the circular-orbit condition, producing the frequency shift in Eq.~\eqref{eq:dOmega}. 
Both contributions follow from expanding the particle energy in Eq.~\eqref{eq:energyW} about a Kerr geodesic.

In the gravitational sector, both the particle's motion and the regular metric it experiences are perturbed. 
The binding-energy correction depends on both the metric perturbation $h^R_{\mu\nu}$ and the frequency shift, so replacing $\Omega_{\rm geo}$ with the corrected frequency alone is insufficient.  
We therefore use $\delta E_{\rm GSF}$ from Eq.~\eqref{eq:dEGSF}, obtained from the redshift invariant and the first law. 
Through 1PA, the circular-orbit binding energy is
\begin{align}\label{eq:Etotal}
	E(r)=\mu E_{\rm geo}(r)+\delta E_{\rm GSF}(r)+\delta E_{\rm SSF}(r).
\end{align}
Here $E_{\rm geo}=W_{\rm geo}$ denotes the specific geodesic energy.

Expanding Eq.~\eqref{eq:energyW} about the circular geodesic through quadratic order in the scalar charge gives the effective mass contribution $\delta_mE=-q\psiR W_{\rm geo}$, and the frequency-shift contribution $\delta_\Omega E=\mu(\partial W/\partial\Omega)|_{\rm geo}\delta\Omega_{\rm SSF}$. 
Using the definition of $W$ and the normalization of the four-velocity, we obtain
\begin{align}
	\frac{\partial W}{\partial\Omega}=-\Big[g_{t\phi}u^{t}+(g_{tt}+\Omega g_{t\phi})\frac{\partial u^{t}}{\partial\Omega}\Big],\qquad
	\frac{\partial u^{t}}{\partial\Omega}=(u^{t})^{3}\big(g_{t\phi}+\Omega g_{\phi\phi}\big) .
\end{align}
The conservative scalar correction to the binding energy is then
\begin{equation}
	\delta E_{\rm SSF}(r)=-q\psiR\,W_{\rm geo}+\mu\,\frac{\partial W}{\partial\Omega}\bigg|_{\rm geo}\delta\Omega_{\rm SSF}(r) .
\label{eq:dESSF_exp}
\end{equation}
In the numerical implementation, we can instead compute the correction as the difference between two particle energies evaluated in the background metric,
\begin{align}\label{eq:dESSF}
	\delta E_{\rm SSF}(r)=\big(\mu-q\psiR\big)\,W\big(\Omega_{\rm geo}+\delta\Omega_{\rm SSF}\big)-\mu\,W\big(\Omega_{\rm geo}\big) .
\end{align}
Subtracting the geodesic energy avoids double counting the leading term in Eq.~\eqref{eq:Etotal}. 
Since Eq.~\eqref{eq:dESSF} leaves the frequency dependence unexpanded, it formally contains terms of order $\mathcal O(d^4)$ and higher. 
In the 1PA treatment, we retain only the $\mathcal O(d^2)$ contribution, which agrees with Eq.~\eqref{eq:dESSF_exp}.

\subsection{Inspiral evolution}
\label{sec:evolution}

We approximate a quasicircular inspiral as a slowly evolving sequence of circular orbits. Combining the gravitational and scalar contributions, we write the evolution equations for the orbital radius and phase as
\begin{align}\label{eq:evolve}
	\frac{dr}{dt}=-\frac{\Edot_{\rm tot}(r)}{dE(r)/dr},\qquad
	\frac{d\Phi_{\phi}}{dt}=\Omega(r) .
\end{align}
The radial equation follows from energy balance, $dE/dt=(dE/dr)(dr/dt)=-\Edot_{\rm tot}$, while the phase accumulates at the instantaneous orbital frequency. 
The evolution is thus determined by $\Omega(r)$, $E(r)$, and $\Edot_{\rm tot}(r)$.

At the leading adiabatic order, conservative self-forces do not enter the dynamics, and each instantaneous circular orbit is a geodesic of the Kerr background. 
At this order,
\begin{align}\label{eq:zeroPA}
	\Omega(r)=\Omega_{\rm geo}(r),\qquad
	E(r)=\mu E_{\rm geo}(r),\qquad
	\Edot_{\rm tot}=\Edot_{\rm grav}+\Edot_{\rm scal}.
\end{align}
Both fluxes are evaluated on the leading-order geodesics.
By contributing to the total energy loss at the adiabatic order, scalar radiation changes the inspiral rate and accumulated phase, even when the conservative SSF is omitted.

At 1PA order, conservative self-forces shift the instantaneous geodesics to the forced circular orbits derived above.
In our model, the orbital frequency and binding energy acquire the corresponding corrections, while the total flux remains the sum of the gravitational and scalar contributions,
\begin{align}\label{eq:substitution}
	& \Omega(r)=\Omega_{\rm geo}(r)+\delta\Omega_{\rm GSF}(r)+\delta\Omega_{\rm SSF}(r),\\
	& E(r)=\mu E_{\rm geo}(r)+\delta E_{\rm GSF}(r)+\delta E_{\rm SSF}(r),\\
	& \Edot_{\rm tot}=\Edot_{\rm grav}+\Edot_{\rm scal}.
\end{align}
The frequency shift changes the rate of phase accumulation at a fixed radius, whereas the binding-energy correction changes the radial inspiral rate through $dE/dr$. 
The conservative scalar contribution thus enters the dynamics through both corrections, whereas scalar radiation contributes to the leading-order energy-loss rate.

Numerically integrating Eq.~\eqref{eq:evolve} gives the orbital radius $r(t)$ and phase $\Phi_\phi(t)$. 
With leading-order Teukolsky amplitudes, the corresponding gravitational waveform can be written
\begin{align}\label{eq:hoft}
	h(t)=\frac{\mu}{D_{S}}\sum_{lm}H_{lm}\big(\Omega(t)\big)\,
e^{-im\Phi_{\phi}(t)},
\end{align}
where $D_S$ is the luminosity distance and $H_{lm}$ denotes the leading-order amplitudes computed along the background sequence of circular geodesics. 
Conservative self-force corrections enter the waveform primarily through the inspiral trajectory and phase. 

\section{Conservative scalar self-force and the induced dephasing}
\label{sec:results}

We now examine the conservative SSF and its effect on circular orbit dynamics and the accumulated inspiral phase. 
Unless otherwise stated, our reference system consists of a Kerr black hole of mass $M=10^6M_\odot$ and a scalar-charged secondary of mass $\mu=10M_\odot$, with mass ratio $\epsilon=\mu/M=10^{-5}$. 
We follow the secondary on a prograde, quasicircular equatorial inspiral over an observation time of $T_{\rm obs}=1\,{\rm yr}$. 
The self-force-corrected ISCO radius $r_{\rm ISCO}^{\rm SF}$ is located at the minimum of the forced-orbit binding energy $E(r)$, where $dE/dr=0$. 
This energy includes the conservative SSF, the effective mass correction, and the conservative GSF.

We focus on prograde orbits with $0\le a\le0.99$. 
Retrograde orbits have larger ISCO radii, so a one-year retrograde inspiral lies predominantly in a weaker-field region, where $\psi^R$ and its gradient are smaller and conservative effects are weaker. 
Our code also applies to retrograde orbits and has been checked against the retrograde results of Ref.~\cite{Warburton:2010eq}. 
Scans over the signed spin parameter show that, as the spin becomes increasingly negative, both the precision of scalar-charge measurements and the distinguishability of the conservative force decrease monotonically. It is caused by fewer inspiral cycles for these systems.
The Schwarzschild results therefore provide an optimistic bound for retrograde systems, which are not shown separately below.

To isolate the conservative scalar dephasing, we compare two inspirals with identical intrinsic parameters, initial orbital frequency, and initial phase. 
Both models include the conservative GSF as well as gravitational and scalar radiative fluxes. 
They differ only in whether the conservative scalar correction is included. 
After the same observing time, we define the phase difference in the dominant $m=2$ gravitational-wave mode as
\begin{align} \label{eq:results_dephasing}
	\Delta\phi_{\rm cons}=2\left[\Phi_\phi^{\rm SSF}(T_{\rm obs})-\Phi_\phi^{\rm ref}(T_{\rm obs})\right].
\end{align}
This comparison isolates the additional phase due to the conservative SSF, distinct from the dephasing caused by scalar radiation. 
We first examine the local radial force and then show how it combines with the effective mass correction to determine the accumulated dephasing.
For the reference system with $a=0.9$ and $d=0.1$, scalar radiation produces a one-year dephasing of approximately $1.4\times10^3 \,\mathrm{rad}$ relative to a model without scalar radiation. 
The conservative SSF contributes only $6.5\times10^{-3}\,\mathrm{rad}$. 

\begin{figure}[t]
\includegraphics[width=0.92\textwidth]{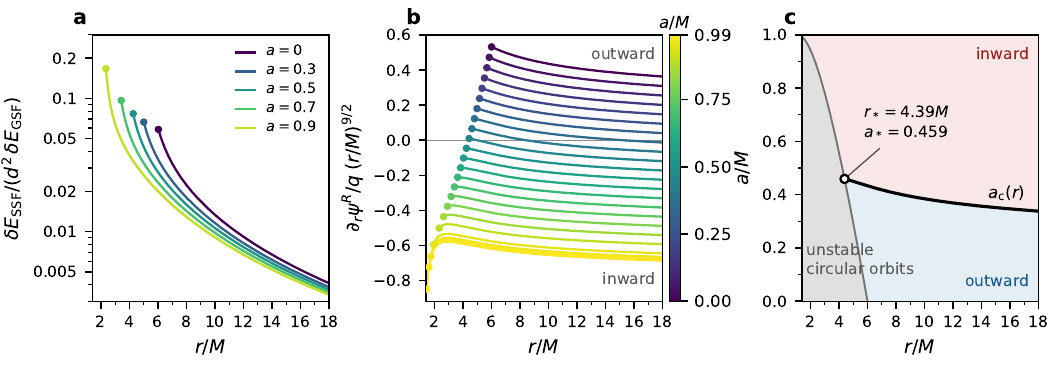}
\caption{
(a) Ratio of the conservative SSF and GSF corrections to the binding energy in Eq.~\eqref{eq:Etotal}, $(\delta E_{\rm SSF}/\delta E_{\rm GSF})/d^{2}$, for spins $a=0$, $0.3$, $0.5$, $0.7$, and $0.9$. 
Each curve ends at its corresponding ISCO, marked by a dot.
(b) Radial regular-field gradient $\partial_r\psiR/q$, rescaled by $(r/M)^{9/2}$ for different primary spins. 
Colors distinguish the primary spins, and dots mark the corresponding ISCOs. 
The radial SSF is $F_r^{\rm SSF}=q^2\partial_r(\psiR/q)$. 
(c) Critical spin $a_{\rm c}(r)$ at which the radial force vanishes (black curve) and the ISCO curve (gray). 
They intersect at $(r_*/M,a_*)=(4.39,0.459)$.
\label{fig:one}}
\end{figure}

To assess the relative importance of the conservative SSF and GSF, we compare their corrections to the binding energy for circular orbits. 
The radial component of the GSF is gauge dependent, so we use the binding energy instead, as it enters the inspiral evolution through energy balance. 
Figure~\ref{fig:one} (a) shows the normalized ratio $\delta E_{\rm SSF}/(d^{2}\delta E_{\rm GSF})$ of the two corrections in Eq.~\eqref{eq:Etotal} as a function of orbital radius. 
At the perturbative order considered here, the unnormalized ratio is independent of the mass ratio and proportional to $d^{2}$, so the normalization removes the dependence on the scalar charge. 
At large orbital radii, the normalized ratio is of order $10^{-2}$ or smaller and varies little with spin at a given radius. 
The scalar correction becomes relatively more important at smaller radii. 
As increasing prograde spin moves the ISCO inward,  the ratio evaluated at the ISCO increases.  
Even for $d=1$, however, the scalar correction at the ISCO remains below one tenth of the gravitational correction for $a\leq 0.7$.

For an equatorial circular orbit, the covariant radial component of the conservative SSF is $F_r^{\rm SSF}=q\,\partial_r\psiR$. 
In the linear scalar perturbation model, $\psiR\propto q$, so the force direction is independent of the sign of the charge. 
Figure~\ref{fig:one} (b) shows the rescaled radial gradient as a function of orbital radius and primary spin. 
For Schwarzschild, the force points outward throughout the computed radial range, in agreement with Ref.~\cite{Diaz-Rivera:2004nim}. 
Increasing prograde spin reduces the force at a fixed radius, which changes continuously from positive to negative values. 
For $a\lesssim0.34$, the force points outward throughout the range $r\le18M$. 
For $a\gtrsim0.46$, it points inward along all stable circular orbits.
At intermediate spins, the force crosses zero at a finite radius. 
This reversal is also visible in earlier Kerr self-force data~\cite{Warburton:2010eq}. 
Here we determine the spin at which the force changes sign and trace the resulting boundary down to the ISCO.

At each radius, we define the critical spin $a_{\rm c}(r)$ by $F_r^{\rm SSF}=0$. 
Figure~\ref{fig:one} (c) shows that $a_{\rm c}$ increases monotonically as the radius decreases over the range considered. 
Thus, the force becomes inward only at higher prograde spins closer to the black hole. 
The critical curve intersects the ISCO at $(r_*/M,a_*)=(4.39,0.459)$. 
Inside this intersection, the zero crossing occurs only on unstable circular orbits and therefore does not directly affect the inspiral. 

\begin{figure}[t]
\includegraphics[width=0.92\textwidth]{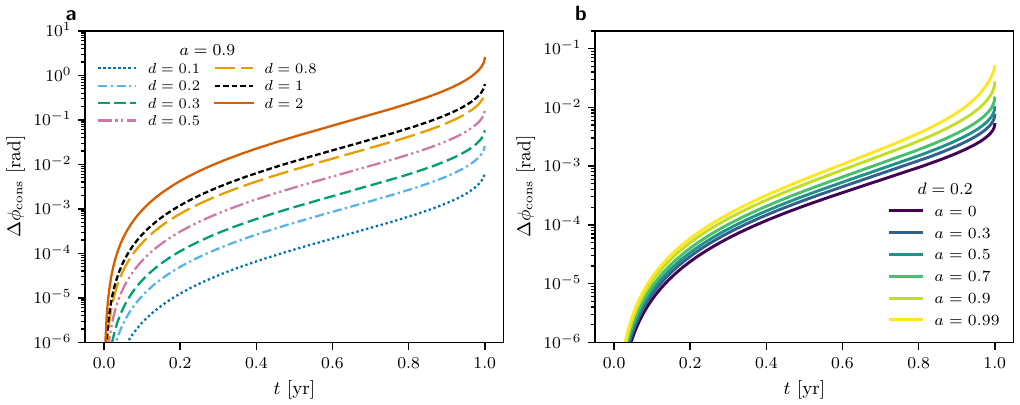}
\caption{
Accumulated phase difference due to the conservative SSF as a function of evolution time for $M=10^6M_\odot$ and $\mu=10M_\odot$. 
(a) Phase changes for different scalar charges at fixed primary spin $a=0.9$. 
(b) Phase changes for different primary spins at fixed scalar charge $d=0.2$. 
\label{fig:two}}
\end{figure}

The reversal of the local force also changes the sign of the corresponding forced-orbit frequency shift. 
As shown in Eq.~\eqref{eq:dOmega}, an outward force decreases the orbital frequency at a fixed radius, whereas an inward force increases it. 
However, the sign of this local correction does not determine the accumulated dephasing. 
Since the conservative SSF also modifies the binding energy, whose radial derivative enters the inspiral rate. 
The net dephasing must therefore be evaluated over the full inspiral, accounting for both conservative corrections and the total radiative flux.

Figure~\ref{fig:two} shows the accumulated phase difference between the two models. 
The dephasing grows more rapidly as the orbit enters the strong-field region, with most of the contribution arising from the late inspiral. 
Its magnitude reflects the combined effects of the radial force and the effective mass correction along the trajectory.

\begin{figure}[t]
\includegraphics[width=0.92\textwidth]{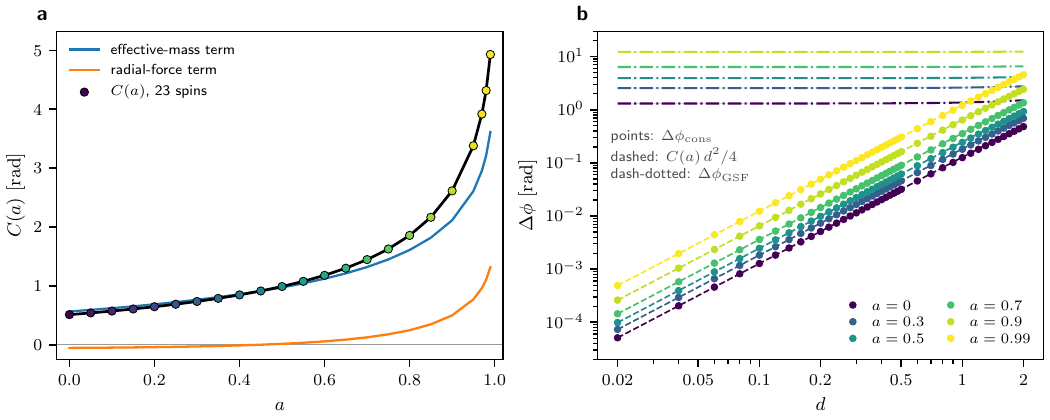}
\caption{\label{fig:three}
Dependence of the conservative scalar dephasing on primary spin and scalar charge for an EMRI with $M=10^6M_\odot$ and $\mu=10M_\odot$ in a one-year observation. 
(a) The coefficient $C(a)$ defined in Eq.~\eqref{eq:C}, with separate contributions from effective mass correction and the frequency shift induced by the radial force.
(b) Conservative dephasing $\Delta\phi_{\rm cons}$ as a function of scalar charge $d$ for several black hole spins. 
The dashed curves show the leading-order behavior $C(a)d^{2}/4$. 
For comparison, the dash-dotted lines show the conservative GSF dephasing $\Delta\phi_{\rm GSF}$ for the same inspiral setups.
}
\end{figure}

Over the scalar charge range considered, the conservative dephasing at the end of a one-year inspiral approximately follows
\begin{equation}
    \Delta\phi_{\rm cons}
    =C(a)\,\frac{d^2}{4}+\mathcal{O}(d^4),
    \label{eq:C}
\end{equation}
where $C(a)$ depends on the primary spin, binary parameters, observing time, and termination prescription. 
As shown in Fig.~\ref{fig:three} (a), $C(a)$ grows monotonically with prograde spin, rising more rapidly at high spins.
As the ISCO moves inward, the observed inspiral reaches regions of stronger curvature, where both the regular scalar field and its radial gradient grow larger. 
This enhances the conservative corrections to the orbital dynamics and yields greater accumulated dephasing for a given scalar charge. 
Figure~\ref{fig:three} (b) shows that the dephasing remains approximately quadratic in $d$ over $0.02\leq d\leq2$.
This behavior follows from the linear scaling $\psiR\propto q$, because both the radial SSF and the effective mass correction involve products of $q$ with $\psiR$ or its radial derivative.
So their leading contributions are therefore proportional to $q^2\propto d^2$.

The smooth increase in $C(a)$ is consistent with the local force reversal shown in Figs.~\ref{fig:one} (b) and \ref{fig:one} (c).
Equation~\eqref{eq:dESSF_exp} separates the scalar binding-energy correction into the effective mass term $-q\psi^R W_{\rm geo}$ and the frequency-shift term $\mu(\partial W/\partial\Omega)\delta\Omega_{\rm SSF}$. 
Their respective contributions to $C(a)$ are shown separately in Fig.~\ref{fig:three} (a). 
The contribution associated with the radial force changes sign near $a\simeq0.448$, close to the intersection of the local force boundary and the ISCO at $a_*=0.459$. 
The effective mass contribution, however, remains positive and dominates throughout the spin range considered. 
The local force reversal is therefore visible in the radial-force contribution but produces neither a zero crossing nor a pronounced feature in the total $C(a)$. 

For comparison, the dash-dotted lines in Fig.~\ref{fig:three}(b) show the conservative gravitational dephasing $\Delta\phi_{\rm GSF}$ for each spin, computed with the same inspiral setup. 
Both dephasings increase with the black hole spin for prograde orbits, but the fractional increase is larger for the gravitational contribution. 
At small scalar charges, the ratio of the scalar to the gravitational dephasing is below $10^{-3}$. 
The approximate $d^{2}$ scaling of the scalar dephasing suggests that the two contributions could become comparable only for $d\gtrsim 2$. 
Thus, although the two conservative effects enter at the same order in the mass-ratio expansion, the scalar dephasing remains much smaller than its gravitational counterpart over the parameter range considered here.

\begin{figure}[t]
\includegraphics[width=0.92\textwidth]{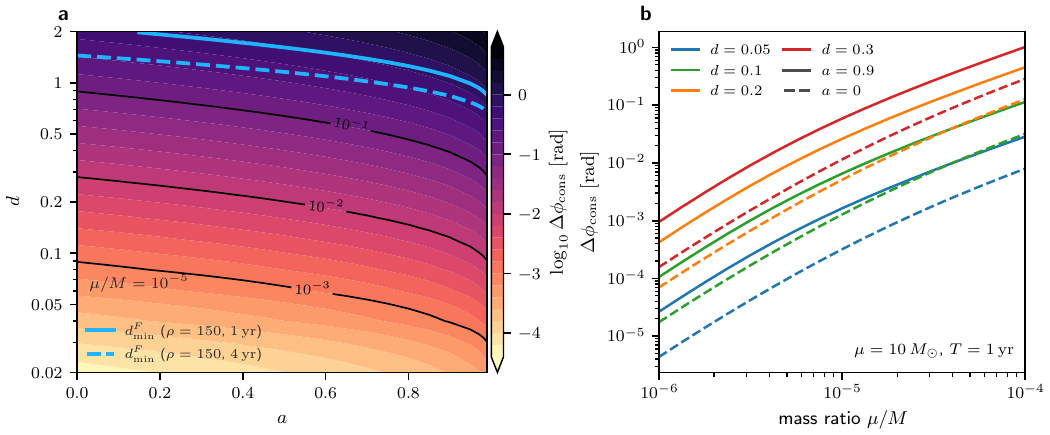}
\caption{\label{fig:four}
(a) Logarithm of the conservative dephasing, $\log_{10}\Delta\phi_{\rm cons}$, in the spin-charge plane for a one-year inspiral at fixed $\mu/M=10^{-5}$. 
Black contours indicate $10^{-3}$, $10^{-2}$, and $10^{-1}$ rad. 
Blue curves show the fixed-parameter distinguishability threshold $d_{\min}^{F}(a)$. 
(b) Conservative dephasing as a function of the mass ratio $\mu/M$ at fixed $\mu=10M_\odot$. 
Solid and dashed curves correspond to $a=0.9$ and $a=0$, respectively, with colors denoting scalar charge.}
\end{figure}

The coefficient $C(a)$ depends on both the background geometry and the portion of the inspiral covered by the observation.
In the two-timescale expansion, the 1PA phase  scales as $\mathcal O(\epsilon^0)$ over a fixed frequency interval, with no additional dependence on the mass ratio at this order.
For a fixed observation duration and primary mass, however, a more massive secondary inspirals faster and can sweep through a wider frequency range, accumulating a larger conservative dephasing.
Figure~\ref{fig:four} shows how the conservative dephasing varies with spin, scalar charge, and mass ratio.  
Figure~\ref{fig:four}(a) maps the conservative dephasing in the spin-charge plane at a fixed mass ratio. 
The approximately quadratic dependence on $d$ determines the overall magnitude, while higher prograde spins enhance the accumulated strong-field contribution. 
Consequently, a smaller scalar charge is sufficient to produce a given dephasing at higher spins.
The blue curves indicate the fixed-parameter waveform distinguishability threshold $d_{\min}^{F}$, as to be discussed in Sec.~\ref{sec:bias}. 
Figure~\ref{fig:four}(b) compares the dephasing at different mass ratios for a one-year observation. 
At a fixed primary mass, increasing the secondary mass allows the inspiral to cover a wider orbital interval, resulting in greater conservative dephasing. 
The enhancement with prograde spin remains evident across the mass ratios considered.

These results establish the effect of the conservative SSF on the inspiral phase, but a phase difference alone does not determine observational distinguishability. 
Changes in other source parameters can absorb part or all of the waveform difference. 
The detector response, SNR, and parameter correlations should also be considered. 
We examine these issues through parameter estimation and waveform comparisons in the next section.

\section{Prospects for detection}
\label{sec:pe}

We now consider the implications of the inspiral dynamics for LISA observations. 
Using a Fisher-matrix analysis, we estimate the measurement uncertainty in the scalar charge and the corresponding nominal detection threshold. 
We then examine whether the conservative SSF produces a distinguishable waveform difference when the other source parameters are fixed.

\subsection{Waveform model and Fisher matrix}
\label{sec:waveform}

To construct the LISA signal, we follow the waveform prescription of Ref.~\cite{Maselli:2021men} with the two-channel LISA response in the long-wavelength approximation~\cite{Cutler:1997ta,Barack:2003fp}. 
For equatorial quasicircular inspirals, we retain the dominant $m=2$ harmonic. 
The strain in the two effective Michelson channels $\alpha={\rm I},{\rm II}$ is
\begin{equation}
    h_{\alpha}(t)=\frac{\sqrt3}{2}\Big[F^{+}_{\alpha}(t)\,A\big(1+(\hat L\!\cdot\!\hat N)^{2}\big)\cos\Psi(t)-2F^{\times}_{\alpha}(t)\,A\,(\hat L\!\cdot\!\hat N)\sin\Psi(t)\Big],
\label{eq:hresp}
\end{equation}
where $A=\mathcal A\,(M\Omega)^{2/3}$ is the waveform amplitude, and $\hat L$ and $\hat N$ are unit vectors along the orbital angular momentum and from the detector toward the source, respectively. 
For an equatorial circular orbit, the orbital angular momentum remains aligned with the primary spin, so $\hat L\cdot\hat N$ remains constant throughout the inspiral.

In addition to the orbital phase, the waveform phase includes Doppler modulation from LISA's motion around the Sun,
\begin{equation}
    \Psi(t)=2\Phi(t)+\phi_{0}+2\Omega(t)\,R\sin\theta_{S}\cos\!\big(\bar\Phi(t)-\phi_{S}\big),\qquad \bar\Phi(t)=\frac{2\pi}{1\,{\rm yr}} t,
\label{eq:doppler}
\end{equation}
where $\Phi(t)$ and $\Omega(t)$ are obtained from the coupled evolution in Eq.~\eqref{eq:evolve} and $R=1\,{\rm AU}/c$. 
The angles $(\theta_S,\phi_S)$ specify the source position in ecliptic coordinates, while $(\theta_K,\phi_K)$ give the direction of the orbital angular momentum, which coincides with the primary spin axis. 
The annual detector motion renders the source direction $(\theta,\phi)$  and polarization angle $\psi$ time dependent in the detector frame. 
The corresponding antenna patterns are
\begin{eqnarray}
    F^{+}_{\rm I}=\tfrac12(1+\cos^{2}\theta)\cos2\phi\cos2\psi-\cos\theta\sin2\phi\sin2\psi,\\
    F^{\times}_{\rm I}=\tfrac12(1+\cos^{2}\theta)\cos2\phi\sin2\psi+\cos\theta\sin2\phi\cos2\psi .
\label{eq:pattern}
\end{eqnarray}
Channel II is obtained by replacing $\phi\to\phi-\pi/4$. 
The transformations between $(\theta,\phi,\psi)$ and ecliptic coordinates can be found in Ref.~\cite{Cutler:1997ta}.

We quantify waveform differences and estimate statistical uncertainties using the LISA noise-weighted inner product. 
We use the sky-averaged noise power spectral density $S_n(f)$ from Ref.~\cite{Robson:2018ifk}, including the Galactic confusion noise for a four-year mission, and assign a noise spectrum of $(3/10)S_n(f)$ to each effective Michelson channel.
The inner product for two two-channel waveforms $a$ and $b$, together with the matched-filter SNR $\rho$, is then defined as
\begin{equation}
    \langle a|b\rangle=\sum_{\alpha={\rm I,II}}4\,{\rm Re}\int_{0}^{\infty}\frac{\tilde a_{\alpha}(f)\tilde b_{\alpha}^{*}(f)}{\frac{3}{10}S_{n}(f)}\,df,\qquad
    \rho=\sqrt{\langle h|h\rangle} .
\label{eq:inner}
\end{equation}
Here $\tilde a_\alpha(f)$ and $\tilde b_\alpha(f)$ denote the Fourier-domain signals in channel $\alpha$. 
With this normalization, averaging over sky position, source orientation, and observation epoch is consistent with the definition of the sky-averaged sensitivity $S_n(f)$. 
The overall amplitude scales as $\mathcal A\propto1/d_L$, so we use $\ln d_L$ as an amplitude parameter, with $\Delta\ln d_L=-\Delta\ln\mathcal A$. 
For each numerical signal, the luminosity distance $d_L$ is chosen to give the prescribed SNR $\rho$.

We consider the following eleven-dimensional parameter space,
\begin{equation}
    \theta=(\ln M,\ln\mu,a,d,r_{0},\phi_{0},\ln d_L,\theta_{S},\phi_{S},\theta_{K},\phi_{K}),
\label{eq:params}
\end{equation}
following the Fisher framework of Ref.~\cite{Maselli:2021men}. 
Unless stated otherwise, we use $\theta_S=\phi_S=\pi/2$ and $\theta_K=\phi_K=\pi/4$ as the reference orientation. 
To account for how parameter estimation depends on source position and orientation, we also sample these angles isotropically and report the median uncertainties and their 16th–84th percentile ranges.

Within this waveform model, parameter uncertainties are estimated using the Fisher matrix in the linear signal approximation,
\begin{align}
    \Gamma_{ij}=\left\langle \partial_i h\middle|\partial_j h\right\rangle,\qquad
    \Sigma=\Gamma^{-1},\qquad
    \sigma_i=\sqrt{\Sigma_{ii}},
\label{eq:fisher}
\end{align}
where $\Sigma$ is the covariance matrix in the local Gaussian approximation, and $\sigma_i$ denotes the marginalized $1\sigma$ uncertainty in parameter $\theta_i$. 
Because EMRI waveforms accumulate a large phase over a one-year observation, direct finite-difference derivatives of the waveform can be sensitive to the step-size choice and numerical phase errors. 
To avoid this issue, we differentiate the orbital evolution equations with respect to the model parameters and integrate the resulting sensitivity equations alongside the orbital evolution.


\subsection{Scalar-charge measurements and evidence for a nonzero charge}
\label{sec:posterior}

\begin{figure}[thbp]
\includegraphics[width=\textwidth]{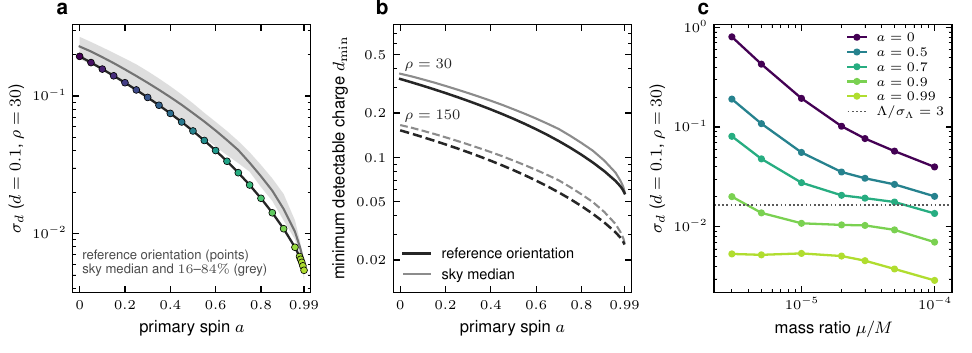}
\caption{\label{fig:sigmad}
(a) Marginalized scalar-charge uncertainty $\sigma_d$ as a function of the primary spin for $d=0.1$, $\mu=10M_\odot$, and $\rho=30$. 
Dots show the reference orientation. 
The gray line and shaded region give the median and $16$--$84\%$ range from sky-position and orientation samples. 
(b) Minimum charge $d_{\min}$ corresponding to a nominal $3\sigma$ rejection of the hypothesis $d=0$. 
Solid and dashed curves show $\rho=30$ and $150$, while black and gray curves denote the reference orientation and sample median. 
(c) $\sigma_d$ versus mass ratio for several spins at $d=0.1$ and $\rho=30$. 
The dotted line shows the nominal charge-presence condition $\sigma_d=d/6$; see Eq.~(\ref{eq:dmin}) and text below.}
\end{figure}

Figure~\ref{fig:sigmad} shows how the scalar-charge uncertainty $\sigma_d$ depends on primary spin and mass ratio. 
Including the conservative SSF changes $\sigma_d$ by less than $10^{-3}$, indicating that the charge measurement precision is primarily determined by the adiabatic scalar radiation. 
As shown in Fig.~\ref{fig:sigmad}(a), for $M=10^6M_\odot$, $\mu=10M_\odot$, and $d=0.1$,  the uncertainty decreases substantially as the prograde spin increases. 
A higher spin brings the ISCO closer to the black hole, allowing the inspiral to probe a larger portion of the strong-field region. 
The resulting orbital evolution helps distinguish the effects of scalar radiation from those of other intrinsic parameters. 
At near-extremal spins, the correlation between $d$ and the primary spin also weakens, further improving the measurement precision.

The dependence on mass ratio follows a similar trend.
As shown in Fig.~\ref{fig:sigmad}(c), a larger mass ratio leads to faster evolution over a fixed observation time. 
For inspirals terminating near the ISCO, this means that the observation begins at a larger radius, providing more information with which to constrain the scalar charge. 
The improvement is particularly pronounced at low spins. 
As $\mu/M$ increases from $3\times10^{-6}$ to $10^{-4}$, $\sigma_d$ in the Schwarzschild case decreases from $0.80$ to $4\times10^{-2}$. 
At $a=0.99$, the corresponding decrease is much smaller, from $5.3\times10^{-3}$ to $2.9\times10^{-3}$. 
This difference can be understood from the greater strong-field coverage already available at high spins, which leaves less room for improvement as the mass ratio increases.
Consequently, the uncertainties at different spins become more comparable at larger mass ratios. 
Although sky position and source orientation affect the absolute uncertainties through the detector response, the overall spin dependence remains similar, as illustrated in Fig.~\ref{fig:sigmad}(a).

The results above quantify the precision with which a nonzero scalar charge can be measured. 
We next ask whether a scalar-charged EMRI can be distinguished from its GR counterpart. 
This requires comparing the charged signal with a zero-charge waveform while allowing the other source parameters to vary. 
We quantify the difference by
\begin{equation}
    \Delta\chi^{2}_{\rm GR}=\min_{\theta\setminus\{d\}}\left\langle h(\theta_0)-h(\theta|_{d=0} )\middle|h(\theta_0)-h(\theta|_{d=0} )\right\rangle,
\label{eq:chi2GR}
\end{equation}
where $h(\theta_0)$ is the injected signal with nonzero scalar charge, and minimization is performed over all other source parameters with $d=0$. 
Since the leading effect of scalar radiation on the orbit is proportional to $d^2$, the waveform derivative with respect to $d$ vanishes at $d=0$. 
The Fisher uncertainty $\sigma_d$ is therefore not well suited to test the zero-charge hypothesis. 
We instead introduce $\Lambda=d^2$, which gives a nonzero leading-order waveform derivative at $\Lambda=0$. 
In the local Gaussian approximation, provided that the quadratic expansion remains valid between the injected signal and the zero-charge limit, the waveform difference can be estimated as $\Delta\chi^2_{\rm GR}\simeq(\Lambda/\sigma_\Lambda)^2$. 
We define a nominal $3\sigma$ charge-detection threshold by  $\Lambda/\sigma_\Lambda=3$, which gives
\begin{equation}
    d_{\min}=\sqrt{3\sigma_\Lambda}\propto\rho^{-1/2}.
\label{eq:dmin}
\end{equation}
The SNR scaling holds when the waveform is approximately linear in $\Lambda$ near zero charge. 
With a nonzero $d$, the local Fisher uncertainties satisfy $\sigma_\Lambda=2d\sigma_d$, allowing us to determine $d_{\min}$ self-consistently from $d=6\sigma_d(d)$ while accounting for the charge dependence of the measurement uncertainty.

\begin{figure}[thbp]
\includegraphics[width=\textwidth]{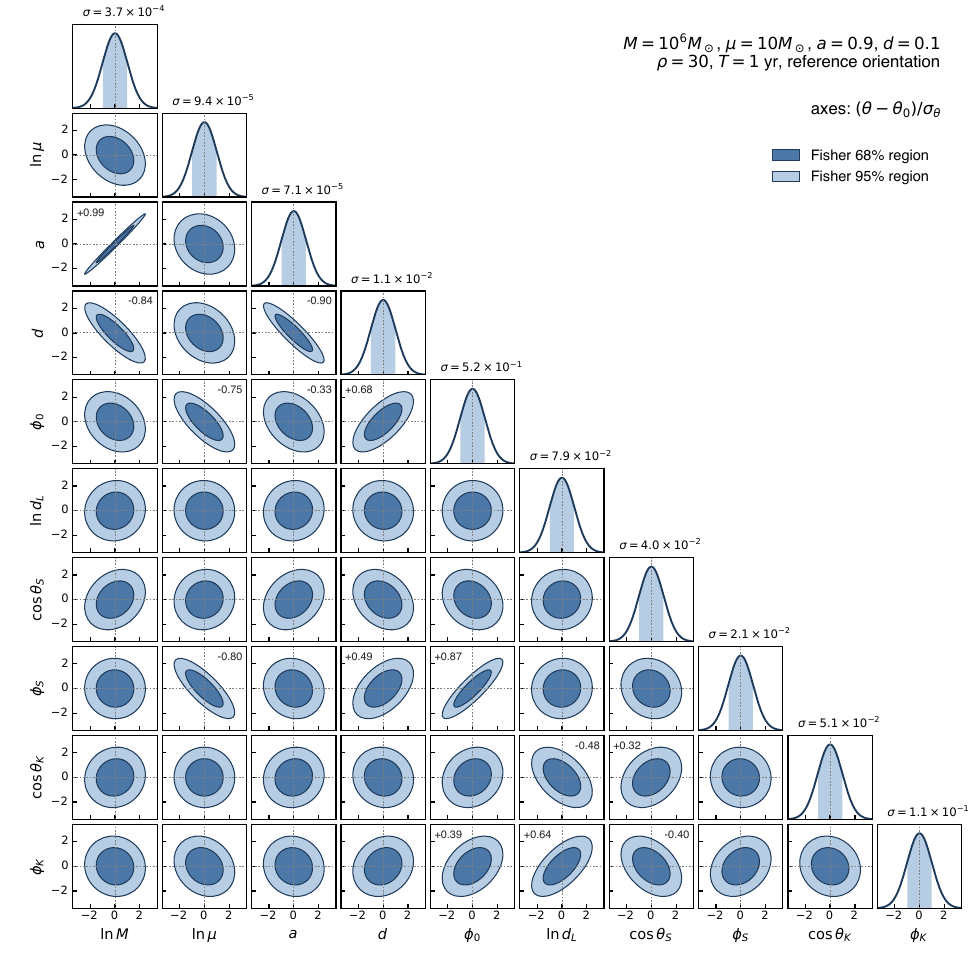}
\caption{\label{fig:corner}
The marginalized parameter distributions from the eleven-dimensional Fisher analysis for the reference system with $M=10^6M_\odot$, $\mu=10M_\odot$, $a=0.9$, $d=0.1$, $\rho=30$, assuming a one-year observation and the reference orientation. 
All parameters are expressed as deviations from their fiducial values. 
Correlation coefficients are labeled only when their absolute values exceed $0.3$.
}
\end{figure}

Figure~\ref{fig:sigmad}(b) presents the corresponding charge-presence sensitivities. 
For a one-year observation at $\rho=30$, the nominal threshold $d_{\min}$ for the reference orientation decreases from $0.34$ for a Schwarzschild primary to $0.081$ at $a=0.9$ and $0.057$ at $a=0.99$. 
At $\rho=150$, the corresponding values are $0.15$, $0.036$, and $0.025$. 
High-spin systems are therefore more favorable for both measuring the charge and identifying an additional scalar degree of freedom in the waveform. 

In a given theory of gravity, the scalar charge depends on the coupling constants and the properties of the compact object~\cite{Maselli:2020zgv,Maselli:2021men}.
For example, in the small-coupling limit of EdGB gravity, a nonspinning secondary black hole of mass $\mu$ has a leading-order scalar charge $d\simeq\alpha/(2\mu^{2})=8\sqrt{\pi}\,\alpha_{\rm GB}/\mu^{2}$, where $\alpha_{\rm GB}$ follows the convention commonly used in gravitational-wave data analysis~\cite{Maselli:2021men,Julie:2019sab,Lyu:2022gdr}. 
Under the $3\sigma$ criterion adopted in the Fisher analysis above, the minimum detectable scalar charge $d_{\min}$ corresponds to a coupling threshold of $\sqrt{\alpha_{\rm GB}}\simeq 0.39\,\sqrt{d_{\min}}\,(\mu/M_\odot)\,\mathrm{km}$. 
For a one-year observation with $a=0.99$ and $\rho=150$, the threshold is $0.62\,\mathrm{km}$ for a $10M_\odot$ secondary and $0.19\,\mathrm{km}$ for a $3M_\odot$ secondary. 
The latter is below the $90\%$ credible upper limits of $0.26\,\mathrm{km}$ and $0.28\,\mathrm{km}$ reported in two analyses of GW230529~\cite{Gao:2024rel,Sanger:2024axs}. 
This suggests that, under the observational assumptions adopted here, in EdGB gravity an EMRI with a lighter secondary could probe part of the coupling range below both GW230529 limits. Nevertheless, our analysis here is more generic, and can be mapped to other scenarios as well.

\begin{figure}[thbp]
\centering
\includegraphics[width=0.6\textwidth]{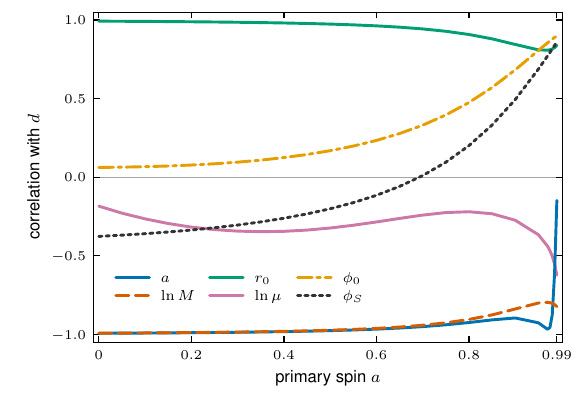}
\caption{\label{fig:degeneracy}
Correlation coefficients of $d$ with six parameters as functions of the primary spin, for the reference system with $M=10^6M_\odot$, $\mu=10M_\odot$, $d=0.1$, $\rho=30$, assuming a one-year observation and the reference orientation. }
\end{figure}

The measurement precision is also limited by correlations between the scalar charge and other source parameters. 
Figures~\ref{fig:corner} and \ref{fig:degeneracy} show the  correlations from the Fisher matrix analysis for the reference system. 
Although $r_0$ is omitted from Fig.~\ref{fig:corner}, it is included in the full Fisher matrix and marginalized over in the results shown.
At $a=0.9$ and $d=0.1$, the scalar charge is strongly correlated with the primary spin, primary mass, and initial orbital radius. 
These correlations arise because each parameter affects the evolution of gravitational-wave frequency. 
A larger scalar charge increases the radiative energy loss and accelerates the inspiral, while changes in the primary mass, spin, and initial radius modify the orbital timescale, the frequency-radius relation, and the observed portion of the inspiral.
Over a finite observation, their effects can partially compensate for one another, producing similar waveform phases. 
Consequently, even a substantial accumulated phase shift does not necessarily translate into a precise measurement of the scalar charge.

The strength of these correlations also depends on the primary spin. 
As shown in Fig.~\ref{fig:degeneracy}, the correlations of $d$ with the primary mass and spin are both close to $-0.99$ in the Schwarzschild limit. 
At $a=0.99$, the correlation between $d$ and spin weakens, helping explain the improved charge measurement precision at high spins. 
By comparison, source position and orientation primarily affect the detector response through amplitude and Doppler modulations and generally show weaker correlations with the scalar charge.

\subsection{Waveform distinguishability of the conservative scalar self-force}
\label{sec:bias}

Although the conservative SSF contributes to the accumulated dephasing, the magnitude of the phase difference alone does not determine whether its effect can be distinguished in the observed waveform. 
To assess this, we compare two waveform models that share the same gravitational and scalar radiative fluxes and conservative GSF corrections. 
The full model includes both the conservative scalar frequency shift in Eq.~\eqref{eq:dOmega} and the associated effective-mass correction, while the reference model omits these terms. 
The two models therefore share the same leading adiabatic evolution, with their waveform differences arising primarily from the conservative scalar contribution to the 1PA phase.

We characterize the waveform difference using the noise-weighted faithfulness~\cite{Maselli:2021men}. 
Denoting the two-channel LISA waveforms with and without the conservative SSF by $h_{\rm SSF}$ and $h_{\rm ad}$, respectively, we define
\begin{equation}
    \mathcal F=\max_{t_c,\phi_c}\frac{\langle h_{\rm SSF}|h_{\rm ad}(t_c,\phi_c)\rangle}{\sqrt{\langle h_{\rm SSF}|h_{\rm SSF}\rangle\langle h_{\rm ad}(t_c,\phi_c)|h_{\rm ad}(t_c,\phi_c)\rangle}}.
\label{eq:faith}
\end{equation}
The maximization is performed over the relative time and constant phase shifts, $t_c$ and $\phi_c$, using the LISA noise-weighted inner product defined in Eq.~\eqref{eq:inner}.
All intrinsic source parameters and initial orbital conditions are fixed.
Following the empirical waveform-accuracy criterion~\cite{Lindblom:2008cm,Maselli:2021men}, we adopt
\begin{equation}
    1-\mathcal F>\frac{D}{2\rho^2},\qquad D=11 ,
\label{eq:faiththr}
\end{equation}
as the condition for a specified level of waveform unfaithfulness.
Here $D$ is the number of waveform parameters. 
We define $d_{\min}^{F}(\rho)$ as the smallest scalar charge satisfying this criterion, which measures the distinguishability of the conservative SSF at fixed intrinsic parameters.

\begin{figure}[thbp]
\includegraphics[width=\textwidth]{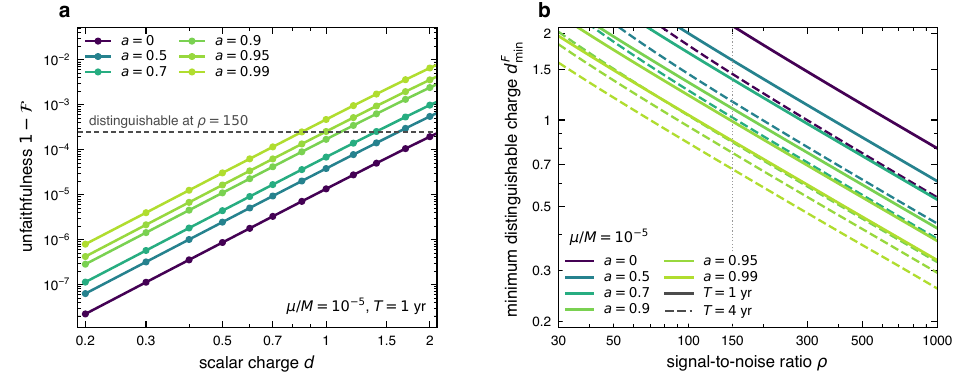}
\caption{\label{fig:faith}
Waveform distinguishability of the conservative SSF for $M=10^6M_\odot$, $\mu/M=10^{-5}$, and the reference orientation. 
Colors denote primary spin. 
(a) Unfaithfulness between the full and adiabatic scalar models as a function of charge for a one-year observation at $a=0$, $0.5$, $0.7$, $0.9$, $0.95$, and $0.99$. 
The dashed line marks the threshold $D/(2\rho^2)$ at $\rho=150$. 
(b) Minimum distinguishable charge $d_{\min}^{F}$ versus SNR for one-year (solid) and four-year (dashed) observations.}
\end{figure}

Figure~\ref{fig:faith}(a) shows that the waveform unfaithfulness $1-\mathcal F$ scales approximately as $\propto d^4$. 
This behavior follows from the quadratic dependence of the conservative dephasing on $d$. 
When the phase difference is small, the unfaithfulness is proportional to the square of the residual phase difference after maximizing over time and constant phase shifts. 
The numerical results confirm the expected scaling, $1-\mathcal F\propto(\Delta\phi_{\rm cons})^2\propto d^4$.

The distinguishability of the conservative SSF improves substantially with an increasing prograde spin. 
As shown in Fig.~\ref{fig:faith}(b), $d_{\min}^{F}$ decreases from approximately $2.1$ to $0.85$ as $a$ increases at $\rho=150$. 
This improvement arises because the ISCO moves inward at higher spins, allowing the inspiral to probe stronger gravitational fields, where most of the conservative dephasing accumulates, as illustrated in Fig.~\ref{fig:two}. 
Longer observations further improve the distinguishability by allowing additional conservative phase to accumulate. 
For $a=0.9$ and $0.99$, extending the observation to four years reduces $d_{\min}^{F}$ to $0.84$ and $0.68$, respectively.
The distinguishability threshold also depends on the SNR through the charge dependence of the waveform unfaithfulness. 
As shown in Fig.~\ref{fig:faith}(b), $d_{\min}^{F}$ scales approximately as $\rho^{-1/2}$. 
This scaling holds only where the power-law approximation remains valid.
For EdGB gravity, we use the leading-order relation between the scalar charge and the coupling to translate the charge thresholds from waveform unfaithfulness into estimates of the coupling scale at which the conservative SSF becomes distinguishable. 
At $\rho=150$ and $a=0.99$, the unfaithfulness thresholds for one and four years of observation for the fiducial system with $\mu/M=10^{-5}$ correspond to $\sqrt{\alpha_{\rm GB}}\simeq 0.36\,(\mu/M_\odot)\,\mathrm{km}$ and $0.32\,(\mu/M_\odot)\,\mathrm{km}$, respectively. 
At the same SNR and spin, a four-year observation of a system with $\mu/M=10^{-4}$ gives $d_{\min}^{F}\simeq 0.59$, corresponding to $\sqrt{\alpha_{\rm GB}}\simeq 0.30\,(\mu/M_\odot)\,\mathrm{km}$. 
A lower scalar charge threshold thus corresponds to a smaller dimensionless coupling $\alpha_{\rm GB}/\mu^{2}$, but the associated length scale $\sqrt{\alpha_{\rm GB}}$ still depends on the mass of the secondary compact object.

\begin{figure}[thbp]
\includegraphics[width=\textwidth]{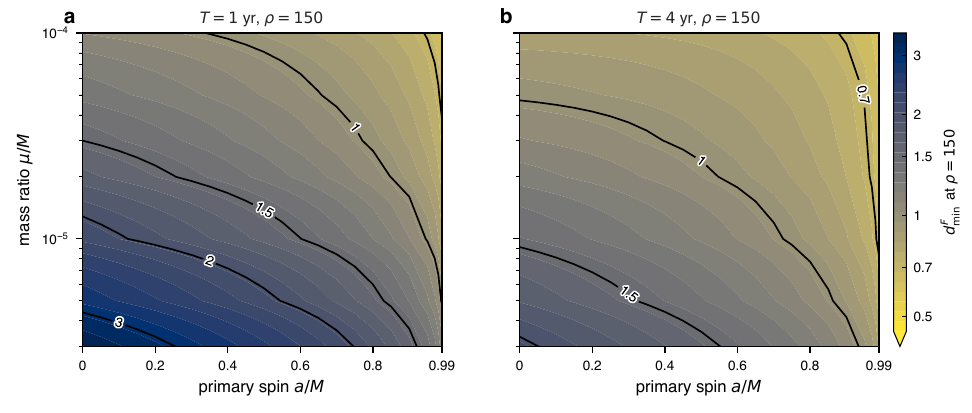}
\caption{\label{fig:faithmap}
Fixed-parameter distinguishability scale $d_{\min}^{F}$ of the conservative SSF in the spin-mass-ratio plane at $\rho=150$, together with the reference orientation. 
Results are shown for observations of (a) one year and (b) four years.
Black contours mark $d_{\min}^{F}=0.7$, $1$, $1.5$, $2$, and $3$.}
\end{figure}

Figure~\ref{fig:faithmap} shows how the distinguishability of the conservative SSF depends on primary spin and mass ratio.
For a fixed observation time and inspiral endpoint, a larger mass ratio allows the inspiral to cover a wider radial interval, leading to greater accumulated conservative dephasing. 
At $\rho=150$, a one-year observation with $\mu/M=10^{-5}$ approaches the adopted unfaithfulness threshold for charges $d\lesssim1$ only at high spins.
Extending the observation to four years further lowers the thresholds and reduces their dependence on spin at larger mass ratios.
These results show that, although high spin strengthens the conservative effect near the ISCO, a wider observed orbital interval can also contribute substantially to the waveform difference. 
The distinguishability of the conservative SSF therefore depends on the accumulated orbital evolution rather than on the late strong-field dynamics alone.

\section{Discussion and conclusions}
\label{sec:discussion}

We have studied how the interaction between a scalar field and a secondary affects the orbital evolution and gravitational wave signal of an EMRI. 
Our model describes a scalar-charged secondary on a quasicircular equatorial inspiral around a Kerr black hole, including gravitational and scalar radiation as well as the conservative GSF. 
Beyond the effects of scalar radiation considered in previous studies, we incorporate the conservative SSF through both the radial force and the regular scalar field at the secondary. 
The former shifts the orbital frequency, while the latter modifies the binding energy through an effective-mass prescription. 
Including both contributions allows us to examine the accumulated conservative dephasing and its implications for scalar-charge measurements and waveform modeling.

We find that the conservative radial SSF can reverse direction as the primary spin increases. 
Along stable prograde circular orbits, the boundary separating outward and inward forces intersects the ISCO at $(r/M,a)\simeq(4.39,0.459)$.
However, this local force reversal does not produce a corresponding sign change in the accumulated conservative dephasing.
The total dephasing retains the same sign over the spin range studied and increases with prograde spin.
We find that the effective-mass contribution dominates over the orbital-frequency correction associated with the radial force. 
This shows that the direction of the local self-force alone is insufficient to determine its cumulative effect on the gravitational-wave phase.

The conservative SSF produces a much smaller phase correction than the adiabatic scalar radiation, as expected from their different orders in the two-timescale expansion.
Consistently with this difference, our Fisher-matrix analysis shows that scalar charge measurements are primarily sensitive to the adiabatic scalar radiation effects, with little change in precision when the conservative SSF is included. 
This improvement is associated with the stronger-field orbital evolution at high spins and the reduced correlations between the scalar charge and other source parameters.

Although the conservative SSF has little influence on the estimated charge uncertainty, it may still be relevant for accurate waveform modeling. 
At small scalar charges, the unfaithfulness between waveforms with and without the conservative correction scales approximately as $1-\mathcal F\propto d^4$, giving a fixed-parameter distinguishability threshold $d_{\min}^{F}\propto\rho^{-1/2}$.
The waveform difference generally increases with primary spin, mass ratio, and observation duration.
For example, a four-year observation of a nearly extremal system at $\rho=150$ gives $d_{\min}^{F}\simeq0.68$. 
As a reference, the coupling scale required to resolve the conservative SSF in EdGB gravity is $\sqrt{\alpha_{\rm GB}}\simeq 0.32\,(\mu/M_\odot)\,\mathrm{km}$.
These results suggest that conservative scalar effects may need to be included when modeling high SNR EMRIs, even when their contribution to scalar charge measurement precision is small. 
However, our waveform comparison maximizes only over relative time and constant phase shifts, with the remaining source parameters held fixed. 
The resulting threshold therefore measures fixed-parameter distinguishability rather than the significance of a conservative SSF detection after a full parameter search.

Our conclusions are subject to several modeling assumptions. 
In particular, the conservative scalar correction to the binding energy is obtained from an effective-mass prescription based on the particle Killing energy $-mu_t$, rather than a complete treatment of the coupled particle-field energy. 
The quantitative conservative dephasing therefore depends on this prescription. 
Our evolution also omits some 1PA contributions and terminates before the transition to plunge. 
In addition, the waveform model is restricted to equatorial quasicircular inspirals, the dominant gravitational-wave harmonic, and an approximate LISA response. 
A more complete treatment of the conservative scalar energy and the remaining PA effects will improve the waveform model. 
Allowing the source parameters to be globally refitted will then be essential for determining whether the conservative SSF produces measurable systematic biases in future EMRI observations.

\section*{Acknowledgments}
We thank Stoytcho Yazadjiev and Daniela Doneva for their helpful discussions.
This work is supported by the Beijing Natural Science Foundation (1242018),  the National Natural Science Foundation of China (12405065, 12465013, 12573042), the Max Planck Partner Group Program funded by the Max Planck Society, and the High-performance Computing Platform of Peking University.
It made use of Python and the open-source software packages NumPy, SciPy, Matplotlib, and Jupyter for numerical calculations, data analysis, and visualization. 
The calculations also relied on the publicly available Teukolsky flux data and waveform amplitudes from FastEMRIWaveforms~\cite{Chua:2020stf,Katz:2021yft}, as well as the PN self-force results of Ref.~\cite{Kavanagh:2016idg}. 
The authors also acknowledge the assistance of AI tools in code implementation.  
All computational methods and results were independently verified by the authors, who take full responsibility for this work.

\providecommand{\href}[2]{#2}\begingroup\raggedright\endgroup

\end{document}